# Socratic Conversational AI for Critical Thinking: When Challenge Feels Productive or Adversarial

Bingyi Han[*]
Department of Computer Science
Saarland University
Saarbrücken, Germany
bhan@cs.uni-saarland.de

Linxin Hua
Monash University
Melbourne, VIC, Australia
linxin.hua1@monash.edu

Hendrik Akyol
Saarland University
Saarbrücken, Germany
s8heakyo@stud.uni-saarland.de

Tomohiro Nagashima
Saarland Informatics Campus
Saarland University
Saarbrücken, Germany
nagashima@cs.uni-saarland.de

## Abstract

In learning, generative AI supports task performance with complete answers yet may reduce critical-thinking engagement: generating, evaluating, and justifying reasoning. We developed Socratic conversational AI (SocCA), which uses sustained, adaptive questioning to help learners articulate and examine their reasoning without supplying answers. In a between-subjects experiment, 165 students constructed ethical arguments with SocCA, answer-providing conversational AI (AnsCA), or a non-conversational AI-generated reference (NonCA). Argument scores improved in all conditions. AnsCA and NonCA yielded higher scores than SocCA, but this advantage appeared concentrated among participants substantially incorporating AI-supplied wording. SocCA participants articulated learned reasoning strategies in greater depth but reported greater frustration. Socratic questioning felt productive when its supportive purpose was clear, but adversarial when participants doubted its standing to challenge them. We contribute a theory-grounded definition and mixed-methods evaluation of SocCA, arguing that critical-thinking support should make challenges legible, actively guide evaluation and calibrate assistance directness while preserving psychological safety.

[*]Corresponding author

## 1 Introduction

Generative AI (GenAI) increasingly participates in everyday human problem-solving by providing immediate recommendations and ready-made answers [9, 41]. In the context of learning, it often serves as an on-demand assistant for explanations, feedback, and writing support, making information more accessible and helping learners complete complex tasks efficiently [1]. Evaluating such support in learning contexts, however, must extend beyond immediate performance and completion efficiency to consider learners' engagement in critical-thinking practices and whether that engagement contributes to learning [22, 61]. *Critical thinking* can be conceptualised as a set of situated reasoning practices involving the examination of claims, evidence, assumptions and alternatives [25]. Ready-made answers may encourage reliance on system-generated reasoning, reducing learners' opportunities to perform these practices themselves [41, 44]. Such reliance is particularly consequential in learning: on the one hand, learners may lack the domain knowledge needed to detect confidently presented AI errors; on the other hand, learners who rely on synthesised answers may develop a shallower understanding of the topic [5, 47]. Recent systematic evidence qualifies this concern: GenAI's cognitive effects depend on pedagogical framing; unstructured use encourages cognitive offloading, whereas inquiry-oriented and scaffolded designs can support critical thinking [44]. However, inquiry-oriented support spans various forms of questioning and answer provision, leaving unclear how specific guidance formats shape learners' engagement in critical-thinking practices, task outcomes, and experiences [3, 44].

Socratic guidance offers a contrasting option to answer-providing assistance [38], by withholding substantive answers and using sequenced questions to prompt learners to articulate, examine, and revise their reasoning [25, 49]. Delivering individualised Socratic guidance that follows learners' evolving reasoning is difficult at scale for human instructors, while many rule-based tutoring systems require designers to anticipate likely responses and author corresponding feedback in advance [55]. GenAI offers opportunities to scale such guidance by generating follow-up questions that adapt to learner responses. Yet adaptive question generation alone neither constitutes Socratic guidance nor guarantees pedagogical value. By exposing uncertainties and challenging assumptions within learners' reasoning, Socratic inquiry can create difficulty that supports learning [10] but also cognitive and affective friction, including frustration and resistance [12, 18]. Given that learners may expect GenAI to provide direct assistance [69] and lack an established pedagogical relationship with the system, how they interpret and respond to this friction remains unclear. Recent GenAI systems described as Socratic range from isolated reflective prompts and question-framed explanations to sustained dialogues, with different approaches to question sequencing, adaptation to learner responses, and answer provision [24, 45, 68, 71]. This variation points to an operational definition gap: GenAI research lacks commonly applied criteria for what qualifies as Socratic interaction. Without clear interaction criteria, empirical evidence about Socratic GenAI remains difficult to interpret consistently.

To address this definition gap, we draw on the Paul-Elder framework of critical thinking and Socratic questioning [25] to operationally define a Socratic conversational AI (SocCA) examined in this study as an LLM-based system that helps learners articulate and examine their reasoning through dialogue in which (1) questions are the primary form of guidance, (2) questions build on learners' preceding responses, (3) questioning systematically probes distinct components of learners' reasoning, (4) inquiry is sustained through sequenced follow-up questions, and (5) the system withholds substantive answers or conclusions. We developed SocCA to meet these criteria and examined it alongside two answer-providing GenAI formats through three research questions:

- RQ1: How do different GenAI support formats shape learners' critical-thinking practices, perceptions, and outcomes?
- RQ2: How do these support formats differ in learners' perceived cognitive and affective experience, and usefulness for task completion?
- RQ3: How do learners interact with and interpret the support they receive?

We conducted a mixed-methods between-subjects online experiment with 165 U.S. university students completing an argumentative-reasoning task. Within this task, we treated critical thinking as situated reasoning practices in constructing and evaluating arguments, attending to reasoning qualities such as the clarity, relevance, logical coherence, depth, breadth, and fairness of participants' expressed reasoning [25]. Participants constructed an initial ethical argument about a hypothetical technology-use scenario and revised it using one of three GenAI support formats: SocCA, which guided revision through structured questioning without supplying answers; answer-providing conversational AI (AnsCA), which provided an AI-generated reference essay and optional follow-up conversation; or a non-conversational AI-generated reference (NonCA), which presented a reference essay only. After using their assigned support to revise their arguments, participants completed a post-task survey. We assessed initial and final argument quality against the Paul-Elder critical-thinking criteria [52], awareness and articulation of reasoning strategies they believed they learned, perceived critical-thinking support, perceived cognitive and affective experiences, AI-wording reuse in revision, log interaction behaviour, and qualitative responses. RQ1 and RQ2 were addressed primarily through quantitative analyses, whereas RQ3 drew on interaction-log and qualitative analyses.

Our findings reveal that all three formats improved argument quality from initial to final submission, but differed in final scores, AI-wording reuse, awareness and articulation of reasoning strategies, and frustration. AnsCA achieved the highest final scores; substantial AI-wording reuse was more prevalent in both answer-providing conditions than in SocCA. In their post-task responses, SocCA participants articulated reasoning strategies in greater depth but reported greater frustration. Qualitatively, participants experienced Socratic questioning as productive challenge when they understood how it advanced their reasoning, and as adversarial friction when its purpose or the agent's standing to challenge them was unclear. Although AnsCA and NonCA both provided complete reference arguments, AnsCA's optional dialogue was used more often to generate submission-ready text than to clarify reasoning, whereas NonCA left participants to select and integrate content without active guidance. These findings highlight a tension between improving immediate task performance and supporting learning through sustained engagement in reasoning. Access to complete AI-generated reasoning can make learners' own examination and justification less necessary for producing a strong task performance, whereas Socratic questioning makes these activities central to the interaction. For activities intended to support critical-thinking practice, our findings motivate designs that actively elicit learners' judgments and justifications.

This work contributes to HCI and AI in Education through:

- **A theoretically grounded five-criterion definition** and design instantiation of a Socratic conversational AI, operationalising sustained, answer-withholding Socratic guidance as a specific GenAI interaction strategy.
- **A systematic empirical evaluation of Socratic conversational AI** against two answer-providing formats, revealing how learners experience Socratic challenge when questioning is delivered by GenAI: as productive challenge or adversarial friction, shaped by their understanding of its purpose and supportive intent.
- **A multidimensional assessment approach** for critical-thinking support in GenAI-assisted tasks, integrating task performance, process evidence (e.g., detectable AI-wording reuse and interaction patterns), perceived support, and awareness and articulation of reasoning strategies. Divergent patterns observed across these measures expose the limits of assessing support through final-artefact quality alone. We therefore advocate combining outcome measures with evidence of how learners produced and engaged with reasoning.
- **A set of empirically grounded design principles** for making Socratic challenge understandable, preserving psychological safety, calibrating direct assistance while guiding evaluation of supplied ideas, and aligning AI-supported activities with the reasoning practices learners are expected to undertake and demonstrate.

# 2 Related work

This section defines critical thinking (Section 2.1), reviews Socratic guidance and establishes our operational definition of Socratic conversational AI (Section 2.2) and develops the study hypotheses based on prior work (Section 2.3).

## 2.1 Critical-Thinking Development and Assessment

Critical thinking has no single universally accepted definition [64]. It is generally treated as a multifaceted construct, although theoretical frameworks differ in the relative emphasis they place on reasoning skills, metacognitive self-regulation, and dispositions toward reasoned inquiry [13, 26, 28, 30, 39, 60]. For instance, Ennis [28] defines critical thinking as reasonable and reflective thinking directed toward deciding what to believe or do. Facione [30] elaborates its cognitive and metacognitive dimensions, conceptualising critical thinking as purposeful, self-regulatory judgment involving interpretation, analysis, evaluation, inference, explanation, and reflective self-correction. Kuhn [39] similarly situates critical thinking in argumentation, emphasising the metacognitive competence to evaluate and regulate one’s reasoning. Siegel [60] makes the dispositional dimension particularly explicit, arguing that critical thinking requires not only the ability to assess the quality of reasons but also a “critical spirit,” a willingness to seek and respond appropriately to reasons when forming or revising judgments [60]. Despite their different emphases, these accounts converge on critical thinking as a reflective, reason-guided process through which people evaluate and regulate their judgments.

Critical-thinking practices can be strengthened through structured activities that prompt learners to articulate and evaluate their judgments [70]. Argumentation offers such activities: as learners construct and revise arguments, they formulate claims, justify them with reasons and evidence, examine assumptions and competing perspectives, and reconsider conclusions [39, 65]. Because these processes become explicit in argumentative tasks, this study uses argument construction and revision as a situated context in which to observe and assess them [27, 39].

Assessing critical thinking is challenging. Common assessment approaches include standardised tests, self-report instruments, and performance-based tasks, each measuring different aspects of critical thinking [13, 27, 59]. Standardised tests typically assess relatively general skills through structured items (e.g., [29, 30]). Self-report instruments capture participants’ perceptions of their own practices (e.g., [54]). Performance assessments elicit reasoning within a concrete task, making participants’ construction and justification of judgments available for evaluation (e.g., [13, 59]). These approaches capture different forms of evidence; assessment format should therefore align with its intended purpose [27]. Ennis [27] argues that no single approach serves every assessment purpose and criticises the limited coverage of standardised tests built around prespecified multiple-choice items. Ennis [27] therefore identified open-ended essays as a potentially comprehensive form of critical-thinking assessment.

Recent HCI and learning research has begun examining how GenAI use influences critical thinking practices and how GenAI could be designed to facilitate them. Survey studies associate AI reliance with cognitive offloading and reduced engagement in critical thinking [34, 41]. HCI interventions have reduced overreliance by eliciting an initial judgment before showing AI advice [17] and supported reflective writing revision by decomposing feedback and guiding revision planning [72]. From the perspective of learning, structuring GenAI to provide hints rather than direct answers mitigated the learning impairment observed with unrestricted GPT access [5]. These studies indicate that the outcomes of GenAI support depend on how assistance structures users’ reasoning activity. Evaluating these outcomes, however, requires attention to measurement: self-report and performance measures can yield divergent findings in situated reasoning tasks. Zhi et al. [73], for example, found that GenAI use improved critical-thinking essay performance under time pressure and impaired it when more time was available, while self-assessments varied little across conditions. This divergence motivates our multidimensional assessment approach, which combines rubric-assessed argument performance, perceived critical-thinking support, participants’ awareness and articulation of reasoning strategies, qualitative reflections, and process evidence from revisions and interactions. We will detail these measures in Section 3.

## 2.2 From Socratic Guidance to Socratic Conversational AI

Socratic guidance is a longstanding pedagogical approach that supports critical-thinking practices through systematic and sequenced questions. For example, when a learner argues that a policy is fair, a Socratic instructor might first ask how fairness is being defined in that context, then use the response to probe the evidence and assumptions supporting that claim. In Elder & Paul’s account [25], critical thinking provides an analytic framework for examining reasoning, and Socratic questioning puts this framework into practice through disciplined inquiry. Each learner response becomes the basis for further inquiry into the purposes, evidence, assumptions, concepts, inferences, implications, and perspectives underlying a person’s claims [25]. This systematic progression distinguishes Socratic questioning from generic question asking through its systematicity, depth, and sustained examination of the truth or plausibility of ideas [25]. Although an instructor may provide brief framing or clarification, such an interaction remains organised around eliciting, examining, and revising the individual’s reasoning.

However, LLM-based systems described as Socratic have inconsistently operationalised these principles, drawing on different theoretical foundations and interaction rules, particularly around question sequencing, adaptation to learner responses, and content provision (summarised in Table 1). Each approach may serve a legitimate pedagogical purpose; yet, the same Socratic label is applied to systems that differ in how much of the reasoning learners must generate themselves versus how much is supplied by the system. For instance, some translate Paul-Elder-derived Socratic questioning principles into response-contingent questioning that withholds direct answers [32, 71]. Others draw on Paul-Elder principles, sustaining questioning while allowing stepwise explanations of relevant concepts or procedures when learners struggle, yet withhold final solutions [45]. Some systems use Paul-Elder principles to structure responses that provide explanations, evidence, and conclusions before reflective questions [42], or combine adaptive questions with instructor-configured hints and feedback [43]. Other systems implement task-specific questioning policies without a Paul-Elder taxonomy, including guided questions interleaved with brief explanatory feedback [11], teacher-scripted question-only dialogue [68], and one-question-at-a-time prewriting support that refuses text generation [69]. The shared “Socratic” label therefore encompasses different uses of questioning, explanation, and answer withholding, leaving the operational boundary unclear between sustained Socratic inquiry and broader question-led or content-supported guidance.

**Table 1: Theoretical grounding and operationalisation of LLM-based Socratic and structured reasoning-support systems.**

| System & Study | Theoretical Grounding | Operationalisation of Questioning & Support | Study Context |
| --- | --- | --- | --- |
| Socratic Tutor [32] | Paul-Elder principles | Direct answers withheld; tutor restricted to dialogue history and learner input. | LLM-simulated learner; conceptual learning. |
| Socratic LM [45] | Paul-Elder principles + an author-developed learner cognitive-state model | Decomposes problems into stepwise questions. Final solutions are withheld, while explanations of relevant concepts or procedures may be provided when the learner struggles. | LLM-simulated learner, primary-school-level mathematics. |
| S-ICA [71] | Paul-Elder principles + adaptive-learning principles | Prioritises clarification, justification, and refinement rather than supplying immediate answers. Questions may introduce perspectives for further examination. Adaptive-learning principles shaped response-contingent guidance. | University students; research-proposal design. |
| SCMIM [42] | Paul-Elder principles | Structures responses around direct explanations, evidence, assumptions, implications, and conclusions, followed by reflective questions. Questioning organises substantive content support rather than withholding it. | University students; technology application course. |
| Socratic Mind [43] | Paul-Elder principles + Constructivist, metacognitive, and active-learning principles | Uses instructor-configured concepts, acceptable responses, misconceptions, and planned pushback to generate adaptive questions, targeted hints, and formative feedback. (The paper did not specify if final answers are withheld.) | University students; Computing course. |
| Socratic AI Tutor [11] | Guided questioning; no explicit Socratic question taxonomy | Uses incremental guiding questions while providing brief explanations or content feedback after learner responses. | High school students; water-use estimation, opinion writing, physics. |
| Socratic Assistant [68] | Dialogic feedback and argumentative-writing objectives | Prompts were teacher-scripted and organised into families targeting thesis stance, topic-sentence organisation, evidence-claim links, and counterargument-rebuttal. No textual solutions. | University students; Second-language argumentative writing. |
| Question-only chatbot [69] | Flower and Hayes's writing model, Wertsch's mediated-action perspective | Asks one question per turn, probes for descriptive detail, and refuses to generate text for the student. | Lower-secondary students; prewriting dialogue about their hometown. |

Evaluations of these Socratic systems have focused on disparate outcomes, including model capability, interaction quantity, task-specific outcomes, and general self-reported experience. System-oriented studies have evaluated model behaviour using LLM-simulated learners, demonstrating technical feasibility without testing effects on human learners [32, 45]. Human-subject studies have reported mixed findings. For instance, a Socratic tutor increased secondary-school students' conversational turns but did not improve problem-solving performance or retention and was perceived as less helpful than direct assistance [11]. In another study, a Socratic agent improved university students' research-proposal performance and reflective thinking relative to a direct-answer agent, although the conditions used different LLMs [71]. Question-only dialogue improved evidence use and counterargument integration in argumentative writing, but not stance clarity, which is central to overall argument performance [68]. It also supported idea elaboration in descriptive writing while frustrating students who expected direct assistance [69]. Adaptive questions were also reported to help articulate reasoning, confront misconceptions, and improve critical thinking, although its critical-thinking results were assessed through a single open-ended question about perceived change [43].

Across these studies, greater interaction, reflection, or use of specific reasoning practices did not consistently coincide with stronger task performance or perceived helpfulness. Sustained questioning may create desirable difficulties temporarily hindering performance while prompting effortful engagement that can support learning [10]; it may also generate frustration or resistance that discourages continued engagement. Evaluating Socratic challenge therefore requires examining reasoning outcomes alongside learners' cognitive and affective experience and responses during interaction. Existing studies have rarely integrated all three within a systematically operationalised Socratic design.

To address these gaps, we develop an operational definition of Socratic conversational AI for supporting critical-thinking practices by synthesising theoretical accounts of Socratic inquiry with existing AI implementations. From theoretical accounts, we retain question-led, systematic, and sustained examination of users' reasoning [25, 49]. We operationalise conversational adaptation as response contingency, requiring each question to build on the user's preceding contribution [45, 68, 71]. We further treat answer withholding as a defining criterion because substantive answers or conclusions can pre-empt the user reasoning that Socratic questioning is intended to elicit. We therefore define **a Socratic conversational AI as an LLM-based system that helps users articulate and examine their reasoning through dialogue that is question-led, response-contingent, systematic, sustained, and answer-withholding.** These five criteria specify the operational boundary of the answer-withholding SocCA configuration evaluated in this study. This operationalisation allows us to examine sustained questioning as a distinct support format and inform the future design and evaluation of hybrid systems that combine questioning with more direct assistance. Within this operationalisation, systems that append isolated reflective prompts to substantive explanations are Socratic-inspired as they do not meet the criteria of systematic, sustained questioning. Systems that combine systematic questioning with substantive hints or explanations represent hybrid Socratic guidance beyond the answer-withholding configuration examined here. Brief framing and clarification remain compatible with our operationalisation. The SocCA examined in this study was designed to satisfy all five criteria.

## 2.3 Research Questions and Hypotheses

In this study, we compare three GenAI support formats to examine how they shape critical-thinking practices, cognitive and affective experiences, and interaction patterns. The Socratic conversational AI (SocCA) elicits participants' reasoning through systematic, adaptive questions while withholding answers. The answer-providing conversational AI (AnsCA) approximates a common way learners use commercial GenAI: presenting an AI-generated reference essay and allowing participants to request explanations, suggestions, or revision assistance. The non-conversational AI-generated reference (NonCA) approximates the traditional instructional practice of providing a reference argument for independent review, presenting an AI-generated reference argument without conversational follow-up. Across conditions, the AI-generated guidance was designed to provide comparable critical-thinking-related reasoning coverage and depth. Our research questions address *learners' critical-thinking practices, perceptions, and outcomes* (RQ1), *their perceived cognitive and affective experience, and usefulness for task completion* (RQ2), and *how they interact with and interpret the support they receive* (RQ3).

To answer RQ1, we formulate hypotheses across three forms of evidence: task performance (argument quality assessed against Paul-Elder critical-thinking criteria [52]), perceived critical thinking support, and awareness and articulation of the reasoning strategies, which capture what participants recognised and could articulate about those practices. For task performance, prior studies report mixed effects of Socratic support across physics, argumentative writing and research proposal tasks [11, 68, 71]. Direct GenAI assistance can enhance performance on the supported task while encouraging reliance on supplied content [5]. For perceived support, learners have described Socratic systems as supporting reflection and engagement in critical-thinking practices [43, 71]. For awareness and articulation of reasoning strategies, question-led guidance may make these practices more salient by prompting participants to articulate and examine their judgements rather than only receive information [22]. Prior question-led interventions have supported logical discernment, idea elaboration, evidence use, and counterargument integration [24, 43, 68, 69]. We therefore propose:

- H1a: SocCA participants' arguments receive higher scores on the critical-thinking rubric than those of AnsCA and NonCA participants.
- H1b: SocCA participants report greater perceived critical-thinking support than AnsCA and NonCA participants.
- H1c: SocCA participants' awareness and articulation of the reasoning strategies receive higher scores than those of AnsCA and NonCA participants.

RQ2 examines the potential cognitive and affective costs of Socratic guidance. By challenging learners' assumptions and exposing uncertainty, Socratic pedagogy deliberately introduces epistemic tension [18]. Generating and re-examining one's critical-thinking reasoning may therefore require greater cognitive effort than working with supplied reasoning content. Learners may experience this tension as discomfort or frustration, particularly when they seek definitive answers or perceive the questioning as personally challenging [18, 58]. Related HCI research shows that designs requiring more independent thought can reduce AI overreliance while receiving less favourable subjective evaluations [17]. Question-led agents have similarly frustrated users who expected direct assistance [11, 69]. To examine these experiential consequences, we operationalised cognitive demand as perceived mental effort during the activity and affective experience through frustration and positive affect, while assessing perceived usefulness for task completion as a separate evaluative outcome. We therefore propose:

- H2a: SocCA participants report greater mental effort than AnsCA or NonCA participants.
- H2b: SocCA participants report greater frustration than AnsCA or NonCA participants.
- H2c: SocCA participants report less positive affect than AnsCA or NonCA participants.
- H2d: SocCA participants rate the support as less useful than AnsCA or NonCA participants.

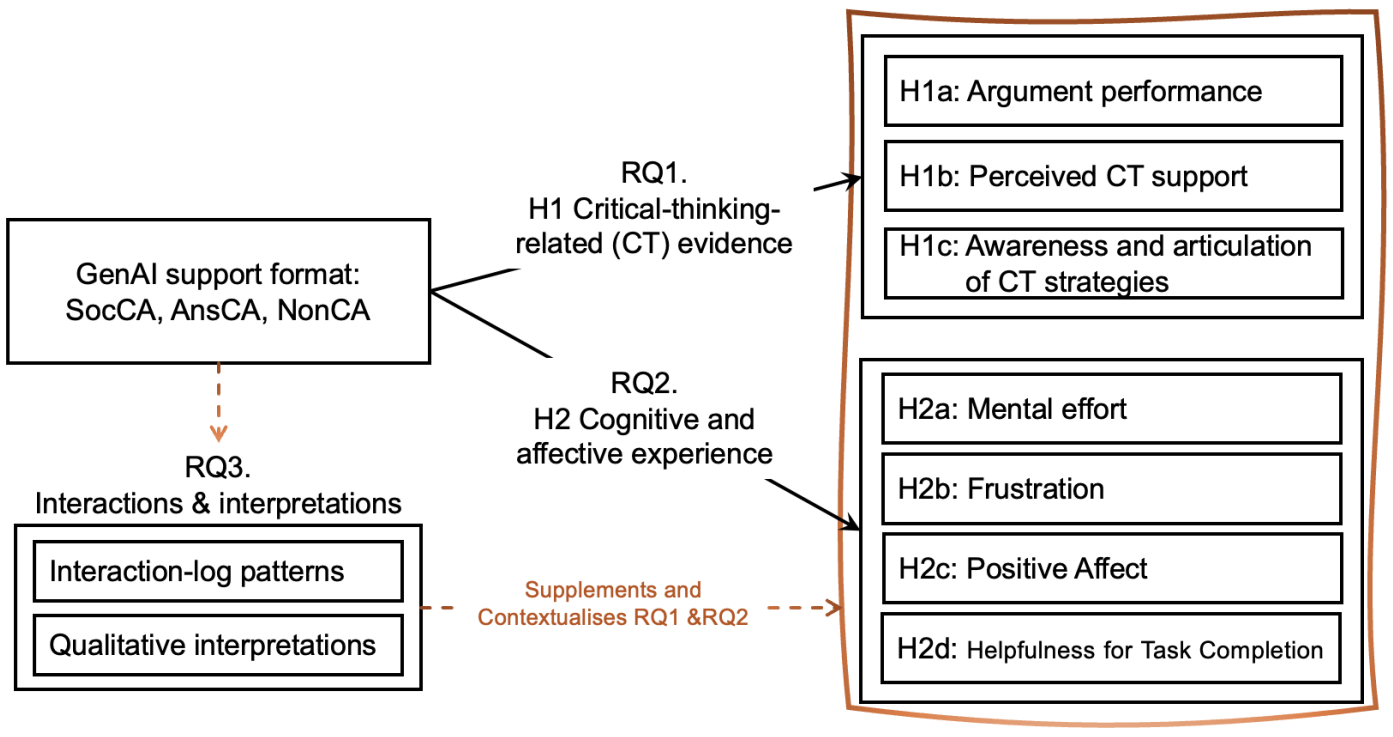

**Figure 1: Research Questions and Hypotheses Design**

Quantitative critical-thinking outcomes and post-interaction ratings offer limited insights into how participants engaged with and interpreted the guidance as the interaction unfolded. We therefore address RQ3 through interaction-log and qualitative analyses, complementing the quantitative findings from RQ1 and RQ2 (Figure 1).

# 3 Method

We conducted a between-subjects experiment in which 165 university students constructed and revised an argument about a hypothetical technology-use scenario, with the support of SocCA, AnsCA, or NonCA. Ethical approval for the study was granted by the Ethical Review Board of the Department of Computer Science at Saarland University (application no. 26-05-6) before data collection.

## 3.1 Experimental Scenario and Argumentation Task

As discussed in Section 2.1, argumentative writing makes critical-thinking practices observable by requiring participants to formulate and justify claims, examine assumptions, and consider alternatives [27, 39, 44]. We therefore used a minimally structured argumentative-writing task, where participants receive only an issue to address, together with a general instruction to take and defend a position [27]. We selected an ethical-analysis task because it requires participants to justify judgments and weigh competing considerations without a single correct answer or standard procedural solution.

The case concerned a university’s proposal to use an AI system to analyse learning-platform data, predict students’ success, and provide personalised intervention. Participants were asked to evaluate whether the proposed use of the AI system was ethically acceptable and to justify their position. Following criteria from prior research, we designed this case to offer multiple defensible positions, be accessible without specialised knowledge, and be unlikely to evoke extreme preconceived views [64]. Figure 2 below shows the case vignette and task instructions in the interface.

## 3.2 Participants

We recruited 175 university students in the United States through Prolific in Spring 2026. Eligibility criteria required participants to report English as their first language and have a 100% prior approval rate on Prolific. Ten records were excluded due to failed attention checks or technical system issues. The final sample comprised 165 participants, of whom 50% identified as female, 47% as male, 2% as non-binary or third gender, and 1% preferred not to report their gender. The sample included 128 undergraduate, 26 master’s, and 9 doctoral students; 2 selected another level of study. Participants were compensated for their contribution at a rate of £17.51/hr. The Prolific recruitment description was identical across conditions (Appendix A.6). Compensation was not contingent on argument quality. A power analysis suggested a minimum of 159 participants was required for a three-group one-way ANOVA, assuming a medium effect size $f = .25$, $alpha = .05$, and 80% power [31].

## 3.3 Study Procedure

Participants entered the study via the Qualtrics platform, reviewed the study information, provided informed consent, and completed demographic questions. They were then randomly assigned in a 1:1:1 ratio to SocCA, AnsCA, or NonCA, and introduced to the task and asked not to use external GenAI tools. Participants read the scenario and submitted an initial argument of at least 100 words before receiving support (see Figure 2 for the interface and Appendix A.7 for the task instructions for each condition). This initial argument served as input for generating the SocCA discussion plan or the reference argument presented in AnsCA/NonCA (detailed in Section 3.4). Thus, each participant received material or support adapted to and grounded in the claims and reasons they had initially expressed. The initial argument score also served as the pre-interaction baseline covariate in the analysis of final argument quality, while the initial text provided reference for tracing the sources of subsequent revisions.

Participants then engaged with their assigned support format. SocCA began with a brief agenda of the reasoning areas to be examined, explaining that there was no single correct answer. It then asked one question at a time, adapting follow-up questions to participants’ responses. AnsCA participants received an AI-generated reference argument with optional follow-up conversation. NonCA participants received an AI-generated reference argument without conversational follow-up. Participants subsequently revised their argument while or after engaging with their assigned support format and submitted a final argument, with no imposed time limit or, in the conversational conditions, dialogue-turn limit. They then completed a post-interaction questionnaire containing seven-point Likert items and open-ended questions.

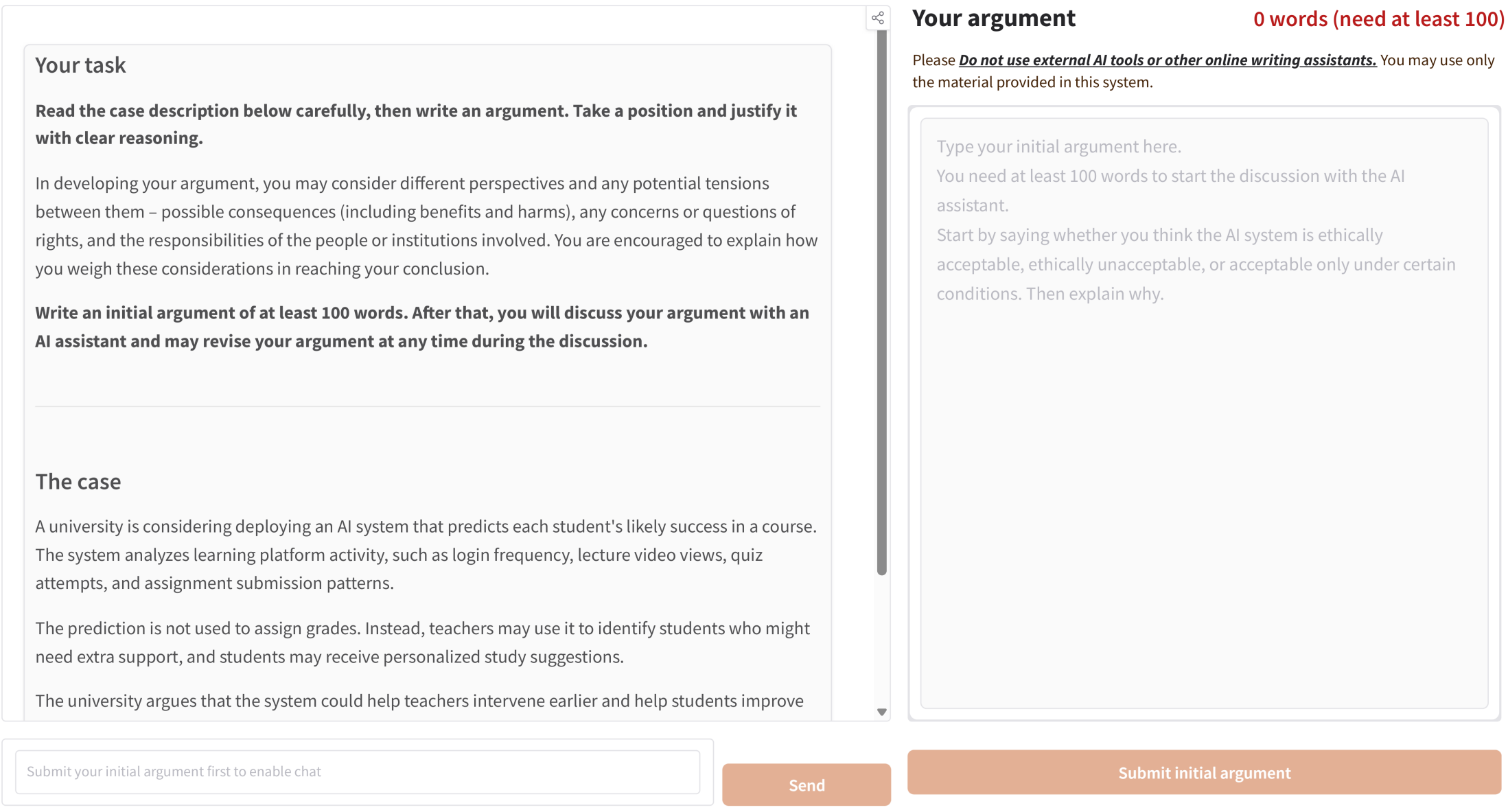

**Figure 2: Task interface and case vignette. All three conditions used the same interface layout, except that NonCA omitted the chat input box in the lower-left corner. All conditions referred to the system as an “AI assistant” in the task instructions.**

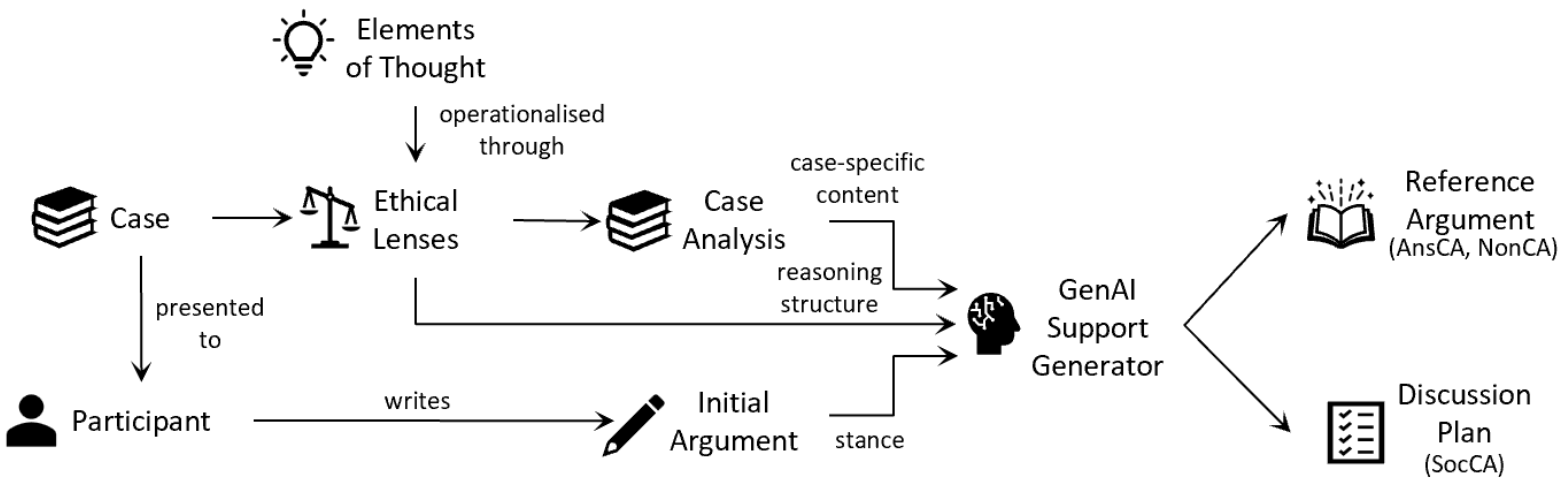

**Figure 3: Shared analytical pipeline for participant-specific support generation. The support generator combined an ethical-lens structure informed by the Elements of Thought framework with case-specific content and the participant’s initial stance to produce either a reference argument for AnsCA and NonCA or a discussion plan for SocCA.**

**Table 2: Three support formats.**

| Format | Support Objective | Interaction Behaviour & Response Policy |
| --- | --- | --- |
| SocCA | Elicit and develop participants’ own reasoning through sequenced questions that encourage reflection on its logical coherence and completeness. | Conducts systematic, response-contingent dialogue guided by a structured discussion plan; asks one question per turn. Withholds conclusions or complete arguments. Avoids giving direct recommendations on what position to adopt. Brief clarification of the questions is permitted. |
| AnsCA | Provide an AI-generated reference argument and direct assistance. | Presents an AI-generated reference argument, followed by optional chat. Responds to participant requests with direct answers, explanations, feedback, suggestions, or revision assistance. |
| NonCA | Provide an AI-generated reference argument for independent review. | Presents an AI-generated reference argument without conversational follow-up or additional support. |

[a] All formats used the same underlying model (gpt-5.4-nano-2026-03-17 with reasoning effort set to low) and were developed from the same reasoning framework.

## 3.4 Experimental Conditions and GenAI Support Development

Three web-based GenAI support formats are summarised in Table 2, and Appendix A.2 compares the support provided by each format.

All three support formats were developed through a shared analytical pipeline (Figure 3). Because the ethical task allowed multiple defensible positions, we generated support that developed each participant’s initial position rather than a fixed model answer. We used Paul-Elder’s Elements of Thought framework [25] as a reasoning structure and operationalised its dimensions through three task-specific ethical lenses: consequences (consequentialism), duties and rights (deontology), and responsibility and character (virtue ethics) [4, 48]. Paul-Elder’s framework specified the reasoning dimensions and their sequence, while the selected ethical lenses contextualised and framed each dimension through a particular form of ethical justification logic (see Appendix A.1 for the complete mapping across the three lenses). A case analysis then grounded this lens-specific structure in the task scenario by supplying the case-specific concepts and information. For each participant, the system identified the ethical lens most closely reflected in the central justification of their initial argument and combined its lens with the fixed case-analysis. This process could generate two artefacts for each participant: a reference argument presented in AnsCA and NonCA, or a discussion plan used in SocCA. Although their content varied across participants, both artefacts were generated through the same procedure using the same framework by Paul-Elder and designed to provide comparable reasoning coverage and depth. Appendix A.2 provides a worked example of this process.

We implemented SocCA using a structured prompt system architecture (Figure 4) that specified the agent’s role, dialogue rules, target reasoning functions, turn-level output constraints, and examples of appropriate responses. Our development of SocCA was informed by Lara and Deckers [40]’s account of how an AI “Socratic assistant” should support moral deliberation, which provided a conceptual and design rationale for the behavioural logic encoded in the SocCA prompt. Rather than prescribing a fixed question script, the discussion plan ordered the reasoning dimensions, identified aspects not yet addressed, and enabled SocCA to generate one response-contingent question at a time. After each participant response, SocCA updated the discussion plan’s reasoning-coverage record and determined whether to continue probing the current reasoning dimension or move to the next, based on whether the identified reasoning gap appeared to have been addressed. SocCA concluded its planned questioning when it judged that the reasoning areas in the discussion plan had been addressed. Participants were informed that they could submit their revised argument before the plan was complete to end the session. During development, the research team iteratively tested the prompts, translating recurring response errors and policy deviations into explicit prompting constraints. The prompts and interface were then refined through expert review of SocCA’s behaviour by ethics experts, and 27 pilot sessions with university students, until each format consistently followed the response policy in Table 2.

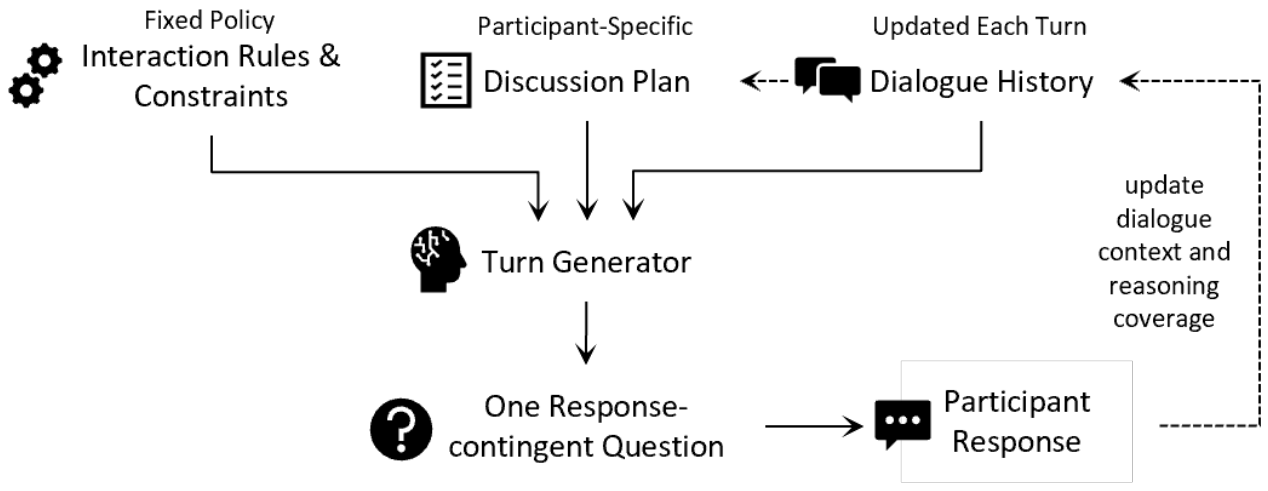

**Figure 4: SocCA question generation across dialogue turns. At each turn, the turn generator combines interaction rules and constraints, a participant-specific discussion plan, and dialogue history to produce one response-contingent question. Dashed arrows show how each participant response updates the dialogue history and the plan’s reasoning-coverage record for the next turn.**

## 3.5 Measures

We adopted a multidimensional assessment approach that combined argument performance, revision traces, self-reports, and coded awareness and articulation of reasoning strategies.

***Rubric-assessed argument quality (addresses H1a).*** We assessed participants’ initial and final arguments using a task-adapted rubric based on the Paul-Elder critical-thinking framework [25, 52]. The framework comprises the *Elements of Thought*, which specify the components of reasoning, and the *Intellectual Standards*, which are applied to these elements to evaluate the quality of that reasoning (Appendix A.3) [52]. Consistent with this relationship, we used the *Elements of Thought* [52] for structuring the reasoning addressed by the support in all three conditions (as introduced in Section 3.4) and applied *Intellectual Standards* [52] to evaluate the reasoning expressed in participants’ arguments. The rubric grouped the *Intellectual Standards* into five task-relevant dimensions: Clarity, Precision, and Accuracy; Relevance and Significance; Logic; Depth; and Breadth and Fairness. These dimensions assessed whether an argument was clearly and accurately articulated, addressed significant aspects of the issue, followed a coherent line of reasoning, engaged with underlying complexities, and considered alternative perspectives fairly. Two external raters with university-level teaching experience in AI ethics jointly evaluated all initial and final arguments using the rubric (Appendix A.4). They worked collaboratively from the outset, discussing and resolving any disagreements before recording the agreed rubric scores. Raters were blinded to condition and whether each argument was an initial or final submission. The rubric assesses five dimensions, each rated from 0 (absent or seriously flawed) to 4 (excellent), for a total score of 0-20.

***Revision attribution - AI-wording reuse (supplementary analysis for H1a).*** We segmented each participant’s initial and final arguments into sentences. Final sentences that were unchanged from the initial argument were treated as carried over; all remaining final sentences were treated as revised. We then measured AI-wording reuse only within these revised sentences. Specifically, we compared their words against all AI-generated text visible to the participant: SocCA agent turns, the AnsCA reference argument and agent turns, or the NonCA reference argument. Following prior text-reuse detection approaches [16, 46], we calculated the proportion of words in revised sentences that belonged to at least one contiguous word sequence that also appeared in the visible AI text. Because the AI-generated text was grounded in each participant’s initial argument and could repeat its wording, we excluded word sequences that also appeared in the initial argument. We calculated this percentage twice, requiring a minimum match of either ten or three consecutive words. The primary ten-word threshold captured extended overlap rather than short, shared phrases; ten words approximated the average length of a punctuation-delimited segment in participants’ arguments ($M = 10.04$). The three-word threshold provided a more permissive sensitivity estimate that captured shorter overlaps, which prior work suggests are unlikely to occur by chance between independent texts [46]. The two thresholds therefore provide stricter and more permissive estimates of detectable AI-wording reuse.

***Perceived critical-thinking support (addresses H1b).*** Participants rated the extent to which they perceived their assigned support as helping to improve the quality of their reasoning across the same five dimensions used in the argument-quality rubric. Table 3 presents the complete survey items shown to participants. Responses were recorded on a seven-point scale from 1 (strongly disagree) to 7 (strongly agree). This composite showed high internal consistency (Cronbach’s $\alpha = .92$ [23]).

***Awareness and articulation of reasoning strategies (addresses H1c).*** Participants listed reasoning strategies they believed they had learned or practised and explained how each supported argument evaluation or revision in an open-ended response. We coded these responses to capture participants’ awareness and articulation of reasoning strategies as expressed in their post-task accounts. This measure did not assess their ability to apply those strategies independently. Before formal coding, two coders jointly reviewed the rubric, independently rated a pilot subset, and discussed discrepancies to establish a shared interpretation of each score level. The coders then independently rated all 165 responses while blinded to condition. Responses were scored from 0 (no perceived learning) to 4 (integrated understanding of multiple transferable critical-thinking principles) in half-point increments.

**Table 3: Survey measures, Likert items, and internal consistency**

| Hypothesis measures | Likert Items and computed internal consistency |
| --- | --- |
| **H1b. Perceived critical-thinking support** [52] | **[Cronbach’s $\alpha = .92$, high reliability]**<br>*“Please indicate the extent to which the system supported the quality of your reasoning during the task.” (1 = strongly disagree, 7 = strongly agree)*<br>**Clarity / Precision / Accuracy:** The system helped me revise my argument so that my main claim was clearer, more specific, and more accurate in relation to the case.<br>**Relevance / Significance:** The system helped me focus my revised argument on the most important and relevant issues in the case.<br>**Logic:** The system helped me make the reasoning in my revised argument more logically connected.<br>**Depth:** The system helped me revise my argument to examine the issue in greater depth.<br>**Breadth / Fairness:** The system helped me revise my argument to include and fairly represent viewpoints different from my own. |
| **H2a. Perceived Mental Effort** [50] | “How much **mental effort** did you invest in completing this task with the given system?” *(1 = very little; 7 = An extreme amount)* |
| **H2b. Frustration** [36] | **[Cronbach’s $\alpha = .85$, high reliability]**<br>*“Please indicate the extent to which you agree or disagree with the following statements about your experience during the task.” (1 = strongly disagree, 7 = strongly agree)*<br>I felt **irritated** during the task.<br>I felt **stressed** during the task.<br>I felt **annoyed** during the task. |
| **H2c. Positive Affect** [8, 35] | **[Cronbach’s $\alpha = .71$, acceptable reliability]**<br>I felt **comfortable** during the task.<br>I felt **supported** during the task.<br>After the task, I felt **confident** about the quality of my argument. |
| **H2d. Perceived Usefulness for Task Completion** [66] | **[Cronbach’s $\alpha = .90$, high reliability]**<br>The system helped me **make progress** during the task.<br>The system made the task **easier to complete**. |

Inter-rater reliability was good (ICC(A,1) = .77, 95% CI [.69, .83]; quadratic-weighted $\kappa = .77$). Analyses used the mean of the two raters' scores, whose reliability was ICC(A,2) = .87, 95% CI [.81, .91]. The complete coding rubric, including score-level definitions, coding indicators, and examples, is provided in Appendix A.5.

***Perceived mental effort, affective experience, and usefulness for task completion (H2a-H2d).*** Perceived mental effort was measured using a single item adapted from the Paas mental-effort single-item scale [50]. To capture the negative affective strain, frustration was measured with three items adapted from the descriptors in the NASA-TLX Frustration dimension [36], which assesses irritation, stress, and annoyance. These three items showed high internal consistency according to Cronbach's Alpha ($\alpha = .85$). Positive affective experience was measured through comfort, feeling supported, and confidence. This composite showed acceptable internal consistency ($\alpha = .71$); results involving it were therefore interpreted cautiously. Perceived usefulness for task completion was measured with two items adapted from the performance- and effort-expectancy constructs in UTAUT [66]. This composite showed high internal consistency (Cronbach's $\alpha = .90$). Survey responses were recorded on a seven-point scale (see Table 3).

## 3.6 Data Analysis

***Quantitative Analysis (RQ1, RQ2)***. For H1a, we ran ANCOVA on final argument-quality scores, with condition as the between-subjects factor and initial score as a covariate. The assumptions of homogeneous regression slopes, $F(2, 159) = 0.66$, $p = .521$, and equal variances, Levene's $W(2, 162) = 1.92$, $p = .149$, were met. Holm-adjusted pairwise contrasts identified condition differences. We also assessed initial-to-final changes within each condition using two-sided paired t-tests, with Holm correction across the three within-condition tests. For the seven-point data (H1b and H2a-H2d), we inspected group-wise distributions and assessed variance homogeneity using Levene's tests; Levene's tests indicated unequal variances only for frustration, $W(2, 162) = 5.90$, $p = .003$. We therefore used Welch one-way ANOVAs with Games–Howell pairwise comparisons for all seven-point measures. H1c was tested using a Kruskal-Wallis test because participants' awareness and articulation of reasoning strategies were assessed using ordinal coded scale. Holm-adjusted Mann-Whitney (U) tests identified pairwise differences.

***Interaction-Log Analysis (RQ3).*** Interaction duration was compared across all three conditions using a Kruskal-Wallis test, and follow-up chat-turn counts were compared between SocCA and AnsCA using a Mann-Whitney U test. We further characterise participants' use of AnsCA's optional follow-up dialogue (RQ3). Two coders first independently reviewed all 55 AnsCA interaction logs and jointly developed a codebook defining three recurring chat-use patterns, reported in Section 4.3. They then independently applied the codebook to all logs. Multiple codes were permitted when a log exhibited more than one pattern. Intercoder agreement was high (Cohen's $\kappa = 1.00$ for each code).

***Qualitative Analysis (RQ3).*** We analysed open-ended responses about participants' experiences using reflexive thematic analysis [14, 15]. The first author read all responses and iteratively generated primarily semantic codes capturing participants' expressed affect, perceived support, challenge, agency, and concerns. Candidate themes were developed by examining patterns of shared meaning across codes and were repeatedly reviewed against the full dataset, including disconfirming cases. Consistent with reflexive thematic analysis [14, 15], weekly peer debriefing within the research team was used to challenge and refine interpretations rather than establish intercoder reliability.

# 4 Findings

The final dataset included 56 participants in SocCA, 55 in AnsCA, and 54 in NonCA. Most participants reported using GenAI regularly, with 72.1% using GenAI at least a few times per week. We report the findings in the order of the three research questions: Section 4.1 examines critical-thinking-related evidence (RQ1). Section 4.2 reports perceived cognitive and affective experiences, and usefulness for task completion (RQ2), while Section 4.3 examines interaction patterns (RQ3). Section 4.4 presents participants' qualitative accounts (RQ3). Section 4.5 synthesises quantitative and qualitative findings. Table 4 summarises the findings and hypothesis decisions.

## 4.1 Critical-Thinking-Related Results

Argument quality on the critical-thinking rubric showed a pattern contrary to H1a: adjusted final scores were highest in AnsCA, intermediate in NonCA, and lowest in SocCA. Scores increased significantly from initial to final submission within every condition (Table 5a). ANCOVA controlling for initial argument quality showed a significant condition effect, and Holm-adjusted pairwise contrasts confirmed significant differences between every pair of conditions (Table 5b-d, Figure 5a). Thus, although SocCA participants improved significantly, their adjusted final scores remained lower than those in both answer-providing conditions. H1a was not supported.

**AI-wording reuse qualified AnsCA's argument quality advantage: substantial reuse was significantly more prevalent in both answer-providing conditions than in SocCA.** Substantial reuse, defined as more than 50% of a participant's revised wording matching the visible AI text, did not differ significantly between AnsCA and NonCA, and the same condition pattern appeared under both matching thresholds (Table 6a; Figure 5b). Notably, **participant-level AI-wording reuse scores in AnsCA and NonCA were polarised, with most revisions exhibiting either low or high detectable overlap with the AI text** and relatively few intermediate cases (Figure 5c). The form of substantial reuse nevertheless differed: *Near-complete AI-worded replacement* – no initial-argument sentence retained and at least 90% AI-text overlap under the ten-word measure – was significantly more prevalent in AnsCA than in NonCA, and did not occur in SocCA (Table 6b). Thus, AnsCA's higher argument quality co-occurred with substantial AI-wording reuse and a greater tendency for that wording to replace, rather than supplement, participants' initial drafts.

Among low-reuse participants (no more than 50% reuse under the ten-word measure), neither adjusted final argument scores nor initial-to-final gains differed significantly across conditions (Table 6c). AnsCA's full-sample argument-score advantage was therefore

**Table 4: Findings and hypothesis [a] decisions by research question**

| Research Focus | Main Finding | Hypothesis Decision |
| --- | --- | --- |
| **RQ1. Critical-thinking-related reasoning practices, perceptions, and outcomes** | | |
| H1a. Argument quality on the critical-thinking rubric | Adjusted final rubric score: AnsCA > NonCA > SocCA.[b]<br>Argument quality increased significantly from initial to final submission within every condition. | Not supported (Opposite ordering observed). |
| Supplementary H1a Analysis. AI-wording reuse in revisions | Prevalence of substantial AI-wording reuse: AnsCA ≈ NonCA > SocCA.<br>Among participants with low AI-wording reuse (≤50% under the ten-word measure), neither adjusted final argument quality nor initial-to-final gains differed significantly across conditions. | |
| H1b. Perceived critical-thinking support | No statistically significant condition difference;<br>Ratings were generally positive. | Not supported. |
| H1c. Awareness & articulation of reasoning strategies | SocCA > AnsCA ≈ NonCA | Supported. |
| **RQ2. Perceived cognitive demand, affective experience and usefulness for task completion** | | |
| H2a. Perceived mental effort | No statistically significant condition difference. | Not supported. |
| H2b. Frustration | SocCA > AnsCA ≈ NonCA | Supported. |
| H2c. Positive affect | No statistically significant condition difference. | Not supported. |
| H2d. Perceived usefulness | No statistically significant condition difference. | Not supported. |
| **RQ3. Participants' interactions and interpretations** | | |
| Interaction-log analysis | AnsCA chat-use was predominantly minimal, with little reasoning-oriented inquiry. Output-oriented use usually coincided with substantial AI-wording reuse in revision. Near-complete AI-worded replacement was more prevalent in AnsCA than NonCA; NonCA participants often incorporated selected AI-generated content into their initial drafts. | |
| Qualitative analysis | SocCA questioning was interpreted as productive challenge or adversarial friction, shaped by its perceived contribution to reasoning and the agent's perceived supportive intent. AnsCA was treated as a revision tool; NonCA as a reference for selective incorporation. | |

[a] We specified hypotheses H1a–H1c and H2a–H2d in the research design before examining the data. We developed the supplementary H1a analysis for AI-wording reuse after examining the data and report them as exploratory. [b] > indicates a significant pairwise difference; ≈ indicates no significant difference and does not establish equivalence. Pairwise comparisons for H1a and H1c used Holm-adjusted p values; H2b comparisons used Games–Howell p values.

**Table 5: Condition differences in critical-thinking-related argument quality**

| Analysis | Statistical Results | | | |
| --- | --- | --- | --- | --- |
| a) Within-condition initial-to-final changes in argument-quality scores | **Condition** | **M_gain** [a] | **95% CI** | **p_adj** |
| | AnsCA | 4.40 | (3.50, 5.30) | $< .001$ |
| | NonCA | 2.67 | (1.93, 3.40) | $< .001$ |
| | SocCA | 1.27 | (0.74, 1.79) | $< .001$ |
| b) Overall condition effect on adjusted final scores (ANCOVA) | ***F*** | ***df*** | ***p*** | ***partial*** $\eta^2$ |
| | 20.31 | 2,161 | $p < .001$ | $= .201$ |
| c) ANCOVA-adjusted final argument-quality scores | **Condition** | **M_adj** | **SE** | |
| | AnsCA | 14.36 | 0.36 | |
| | NonCA | 12.53 | 0.36 | |
| | SocCA | 11.14 | 0.36 | |
| d) Holm-adjusted pairwise contrasts | **Contrast** | **M_diff** | **95% CI** | **p_adj** |
| | AnsCA vs SocCA | 3.22 | (2.22, 4.23) | $< .001$ |
| | AnsCA vs NonCA | 1.83 | (0.82, 2.85) | $< .001$ |
| | NonCA vs SocCA | 1.39 | (0.38, 2.40) | .007 |

[a] Gains represent final minus initial argument-quality scores.

**Table 6: AI-wording reuse and conditional argument-quality analyses**

| **Analysis** | **Statistical Results** | | | | | |
|---|---|---|---|---|---|---|
| a) Substantial AI-wording reuse [a] | **Threshold** | **SocCA** | **AnsCA** | **NonCA** | **Omnibus test** | **Pairwise (Holm-adjusted Fisher’s exact)** |
| | Ten-word | 1.8% | 54.5% | 37.0% | $\chi^2(2) = 37.58$, $p < .001$,<br>Cramér’s V = .48 | SocCA < AnsCA, $p_adj < .001$;<br>SocCA < NonCA, $p_adj < .001$;<br>AnsCA vs NonCA: $p_adj = .084$ |
| | Three-word | 8.9% | 56.4% | 38.9% | $\chi^2(2) = 28.28$, $p < .001$,<br>Cramér’s V = .41 | SocCA < AnsCA, $p_adj < .001$;<br>SocCA < NonCA, $p_adj < .001$;<br>AnsCA vs NonCA: $p_adj = .085$ |

| | | | | |
|---|---|---|---|---|
| b) Near-complete replacement | **SocCA** | **AnsCA** | **NonCA** | **AnsCA-NonCA comparison** |
| | 0/56 (0%) | 19/55 (34.5%) | 6/54 (11.1%) | Fisher’s exact $p = .006$, OR = 4.22 |
| c) Low-reuse subgroup | **Outcome** | **Omnibus test** | ***p*** | **Effect size** |
| | Adjusted final argument-quality score | $F(2, 110) = 0.96$ | .388 | partial $\eta^2 = .017$ |
| | Initial-to-final gain | $F(2, 111) = 0.81$ | .447 | $\eta^2 = .014$ |

[a] *Substantial reuse*: > 50% of revised wording matched the visible AI text, excluding word sequences already present in the initial argument. *Near-complete AI-worded replacement*: no retained initial sentence and ≥90% overlap under ten-word measure. The low-reuse subgroup analysis included 114 participants: SocCA (55); AnsCA (25); NonCA (34).

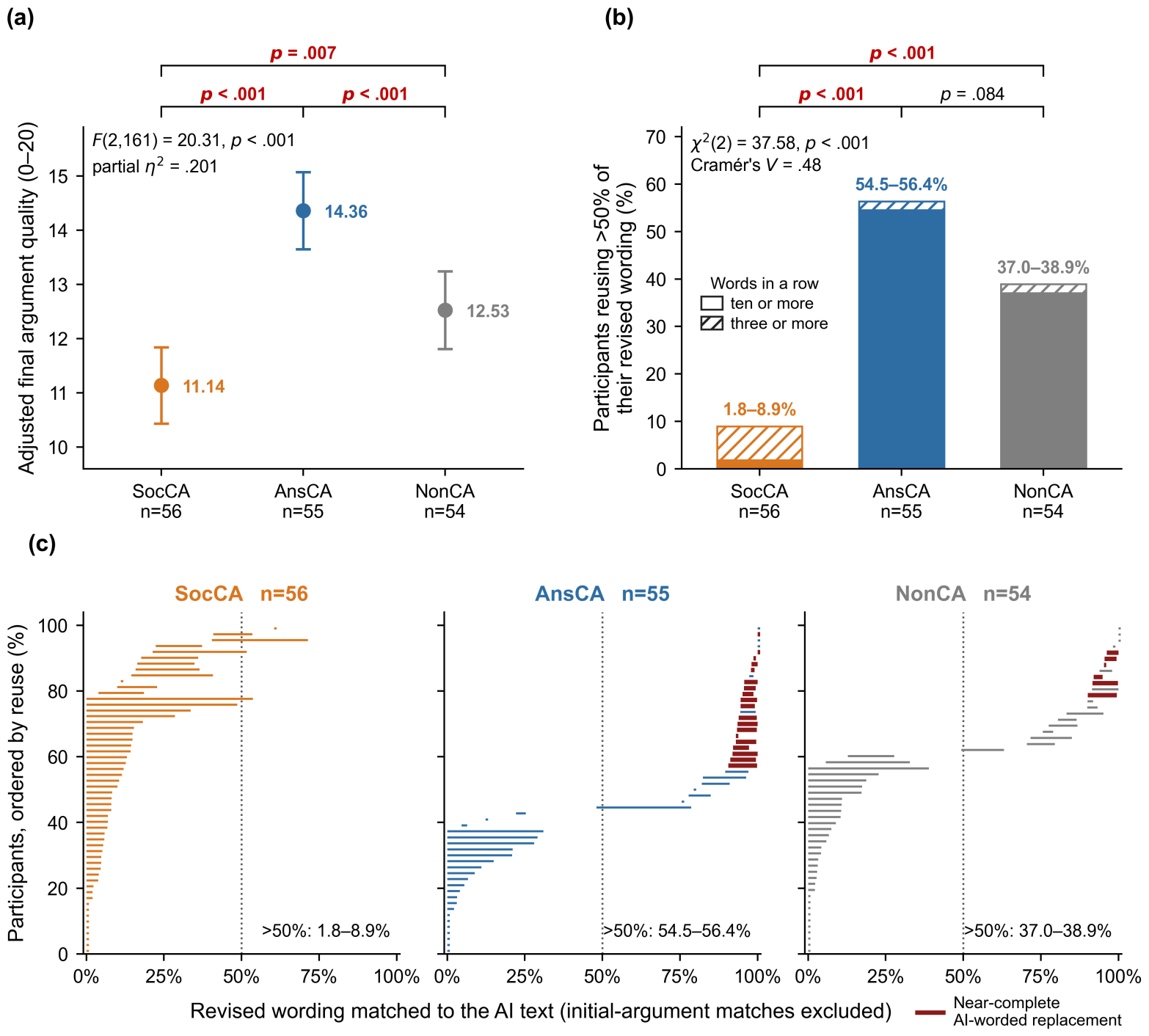

**Figure 5: (a) ANCOVA-adjusted final argument quality means with 95% confidence intervals. (b) Prevalence of substantial AI-wording reuse, excluding word sequences already present in participants’ initial arguments. Solid bars show the ten-word estimate; hatched extensions add cases identified using the three-word threshold. (c) Participant-level reuse distributions under both matching thresholds. Each horizontal line spans a participant’s ten-word estimate (left) to their three-word estimate (right). Dotted lines mark the 50% cutoff. Red lines mark *near-complete AI-worded replacement*.**

**Table 7: Self-reported measures on perceived critical-thinking support (H1b), mental effort (H2a), frustration (H2b), positive affective experience (H2c), and usefulness for task completion (H2d)**

| Outcome | SocCA M(SD) [a] | AnsCA M(SD) | NonCA M(SD) | SocCA vs AnsCA p_adj | SocCA vs NonCA p_adj | AnsCA vs NonCA p_adj |
| --- | --- | --- | --- | --- | --- | --- |
| **H1b. Perceived CT support comp** [b] | 5.43 (1.47) | 5.52 (1.21) | 5.66 (1.11) | .927 | .613 | .806 |
| Clarity | 5.55 (1.58) | 5.89 (1.33) | 5.96 (1.27) | .446 | .296 | .955 |
| Relevance | 5.39 (1.60) | 5.45 (1.53) | 5.70 (1.22) | .976 | .488 | .615 |
| Logic | 5.52 (1.65) | 5.71 (1.30) | 5.74 (1.28) | .777 | .708 | .991 |
| Depth | 5.61 (1.50) | 5.82 (1.31) | 5.94 (1.12) | .709 | .377 | .851 |
| Breadth/Fairness | 5.07 (1.69) | 4.75 (1.81) | 4.96 (1.65) | .591 | .938 | .789 |
| **H2a. Mental Effort** | 5.63 (1.12) | 5.11 (1.29) | 5.31 (1.16) | .067 | .332 | .656 |
| **H2b. Frustration comp** | 3.11 (1.64) | 2.33 (1.11) | 2.41 (1.22) | **.012** | **.033** | .941 |
| Irritated | 3.46 (2.04) | 2.22 (1.27) | 2.39 (1.35) | **< .001** | **.004** | .776 |
| Annoyed | 3.20 (1.81) | 2.24 (1.37) | 2.24 (1.23) | **.006** | **.005** | 1.000 |
| Stressed | 2.66 (1.56) | 2.55 (1.42) | 2.59 (1.54) | .913 | .971 | .985 |
| **H2c. Positive aff. comp** | 5.73 (0.94) | 5.79 (0.84) | 5.69 (0.95) | .915 | .979 | .821 |
| Comfortable | 5.80 (1.13) | 5.96 (0.90) | 5.89 (1.04) | .689 | .911 | .915 |
| Felt supported | 5.54 (1.44) | 5.73 (1.21) | 5.63 (1.09) | .728 | .921 | .897 |
| Confidence | 5.84 (1.01) | 5.69 (1.20) | 5.56 (1.18) | .761 | .367 | .823 |
| **H2d. Usefulness comp** | 5.30 (1.73) | 5.85 (1.28) | 5.73 (1.24) | .141 | .297 | .867 |
| Progress making | 5.52 (1.66) | 5.91 (1.29) | 5.81 (1.20) | .353 | .530 | .918 |
| Easy to complete | 5.09 (1.92) | 5.80 (1.35) | 5.65 (1.47) | .067 | .203 | .841 |

[a] Values are means (SD) on seven-point scales. Outcomes were compared using Welch ANOVAs, with Games-Howell pairwise comparisons. Pairwise p-values are adjusted within each outcome. [b] Comp = composite.

not evident among participants who did not meet the substantial-reuse criterion. Sections 4.3 and 4.4 further examine how these patterns of reuse and incorporation emerged.

**Perceived critical-thinking support (H1b) did not differ significantly across conditions**. A Welch one-way ANOVA found no significant condition effect on the perceived critical-thinking support composite, $F(2,107.1) = .48$, $p = .621$. Ratings were generally positive across all three conditions, and none of the five individual dimensions differed significantly (Table 7). H1b was therefore not supported.

**SocCA participants received highest scores for awareness and articulation of reasoning strategies (H1c).** A Kruskal-Wallis test showed a significant condition difference, $H(2) = 13.59$, $p = .001$, $\epsilon^2 = 0.072$. Holm-adjusted Mann-Whitney tests showed **significantly higher scores in SocCA than AnsCA ($p_adj < .001$) and NonCA ($p_adj = .033$)**; AnsCA and NonCA did not differ significantly ($p_adj = .345$; Figure 6). H1c was therefore supported.

Across RQ1 measures, AnsCA yielded the highest adjusted final argument quality, alongside revisions dominated by reusing AI-generated content. Although perceived critical-thinking support did not differ significantly across conditions, SocCA participants' revisions contained little detectable reuse of visible AI wording, and they received the highest scores for awareness and articulation of reasoning strategies.

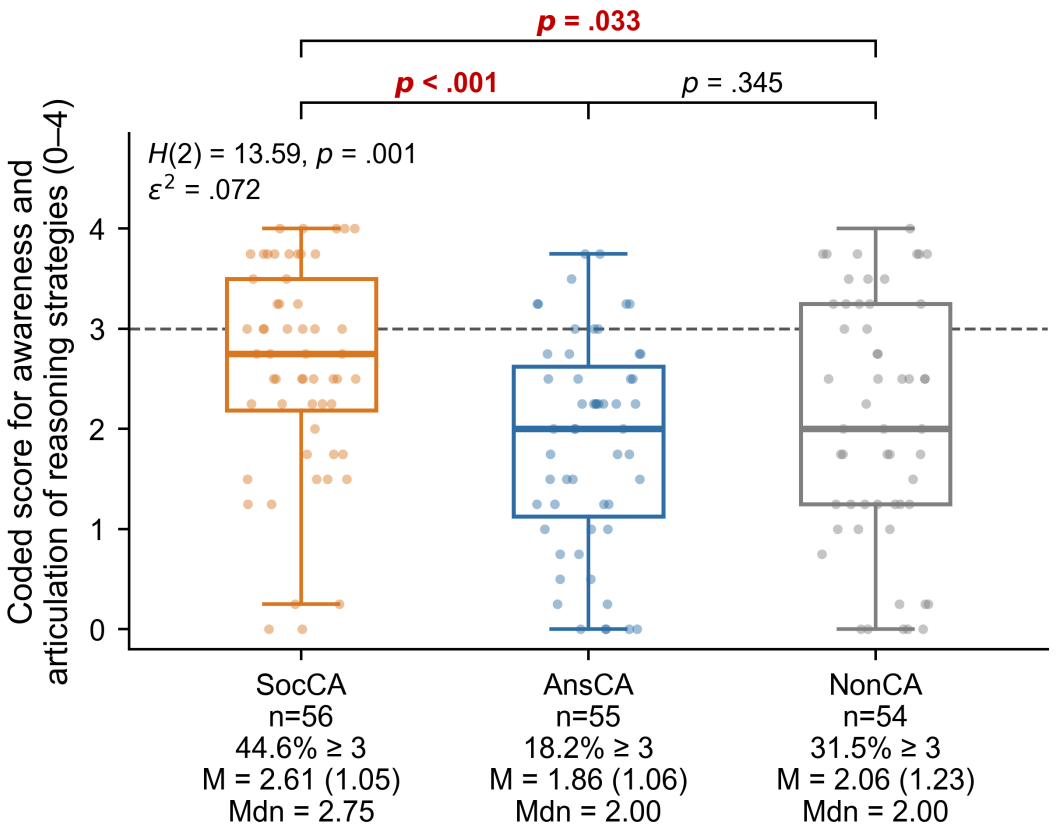

**Figure 6: Distribution of coded scores for participants' awareness and articulation of reasoning strategies across conditions. Points represent participants; boxes show interquartile ranges and medians, with whiskers extending to 1.5 times the interquartile range. The dashed line marks the threshold of 3: mean coded scores of at least 3 indicated that a participant articulated at least one specific critical-thinking principle applicable beyond the task. Percentages beneath each condition show the proportion of participants reaching this threshold.**

**Table 8: Engagement with assigned support**

| Measure | SocCA | AnsCA | NonCA | Test statistic | $p$ | Effect size |
|---|---|---|---|---|---|---|
| Duration (minutes) | 21.2 (15.2, 27.6) | 5.3 (3.4, 8.5) | 5.2 (3.6, 9.8) | $H(2) = 75.16$ | $< .001$ | $\epsilon^2 = .452$ |
| Follow-up chat turns | 9 (7, 13) | 1 (0, 2) | — | U = 2912.50 | $< .001$ | $r_{rb} = .89$ |

[a] Values are medians (Q1, Q3). Duration was compared using a Kruskal–Wallis test; follow-up chat turns were compared between SocCA and AnsCA using a Mann–Whitney U test.

**Table 9: AnsCA chat-use patterns and substantial AI-wording reuse in revisions**

| Chat-use Pattern | Participants, n (%) | Substantial reuse, n/N (%) |
|---|---|---|
| Minimal Interaction | 38 (69.1%) | 17/38 (44.7%) |
| Output-Oriented Engine Use | 14 (25.5%) | 13/14 (92.9%) |
| Reasoning-Oriented Inquiry | 6 (10.9%) | 3/6 (50.0%) |

[a] Multiple chat-use patterns could be assigned to the same log; therefore, category counts exceed 55. Three participants shifted from reasoning-oriented inquiry to output-oriented requests.

## 4.2 Perceived Mental Effort, Affective Experiences, and Usefulness for Task Completion

Across the four self-reported measures (H2a-H2d), perceived mental effort did not differ significantly, $F(2,107.5) = 2.62$, $p = .077$; H2a was not supported. However, frustration differed significantly, $F(2,106.0) = 4.57$, $p = .012$. Games–Howell comparisons showed greater frustration in SocCA than AnsCA and NonCA; AnsCA and NonCA did not significantly differ (Table 7), supporting H2b. Neither positive affective experience, $F(2,107.6) = 0.19$, $p = .827$, nor perceived usefulness for task completion, $F(2,106.7) = 1.87$, $p = .159$, differed significantly across conditions. H2c and H2d were therefore not supported.

Although SocCA participants reported greater frustration than AnsCA and NonCA participants, no significant condition differences were detected in positive affect or perceived usefulness for task completion. The qualitative data in Section 4.4 contextualises this variation by examining when participants experienced Socratic questioning as productive challenge or adversarial friction.

## 4.3 Interaction Patterns with GenAI Guidance

Log analyses revealed significant differences in interaction patterns across conditions (Table 8). Median interaction duration in SocCA was approximately four times that in AnsCA and NonCA. SocCA participants also completed more chat-turns than AnsCA participants. By design, NonCA provided no conversational interaction

Three chat-use patterns emerged from the AnsCA interaction logs (Table 9). *Minimal Interaction* applied only to logs containing no follow-up conversation or only a brief acknowledgement (e.g., “Thank you.”). *Output-Oriented Engine Use* captured requests to shorten, polish, reorganise, or produce submission-ready text. *Reasoning-Oriented Inquiry* captured attempts to clarify, unpack, or extend ideas in the reference argument. Given the typically brief AnsCA dialogues, only three logs contained both output- and reasoning-oriented use; these participants began with reasoning-oriented inquiry and later shifted to output-oriented requests.

Chat-use patterns corresponded sharply to detectable AI-wording reuse. Substantial reuse occurred in nearly all *Output-Oriented Engine Use* cases, but in fewer than half of *Minimal Interaction* cases. The three reasoning-oriented cases with substantial reuse had all shifted to output-oriented requests; none of the three reasoning-only cases showed substantial reuse.

Substantial AI-wording reuse took different forms across the two answer-providing conditions. *Near-complete AI-worded replacement*[1] was significantly more prevalent in AnsCA than in NonCA (34.5% vs. 11.1%; Fisher's exact $p = .006$, OR = 4.22; Section 4.1, Figure 5c), aligning with output-oriented requests to transform the reference argument into submission-ready prose. Participants therefore used complete AI answers more often as customisable replacement drafts in AnsCA and as sources for selective incorporation in NonCA.

## 4.4 Qualitative Reports

Open-ended responses contextualised the quantitative findings by showing how participants explained their experiences and interpreted the role of each support format.

*4.4.1 Understanding the purpose of Socratic questioning shaped whether challenge felt productive or adversarial.* SocCA elicited varied and sometimes internally mixed accounts.[2] Participants frequently described the same interaction as both frustrating and helpful. In their post-task responses, some participants explicitly contrasted initial confusion or frustration with a later recognition of how successive questions contributed to examining their reasoning. How participants came to understand the purpose of the Socratic questioning shaped their perceptions of SocCA's role and the challenge it introduced.

At the beginning of the interaction, the purpose of individual questions was not always apparent to participants. However, for some participants, this initial interpretation changed as the interaction progressed. SocCA-011 reported frustration and confusion in response to the initial questions but found the interaction more helpful after requesting clarification. As later Socratic questions built on participants' earlier responses, they began to recognise that the interaction was exposing assumptions, implications, or perspectives they had overlooked. SocCA-020 consequently "*found it frustrating at first but supportive later*," while SocCA-047 "*felt irritated at first*" but, "*after a few rounds of interaction with the AI*," realised that it "*was there to truly help*." For these participants, the value of the questioning became clearer only after the dialogue had unfolded across several turns.

[1] Defined as retaining no sentence from the initial argument while matching at least 90% of the revised wording to the visible AI text under the primary ten-word measure.

[2] In a supplementary descriptive categorisation, we interpreted 38 out of 56 SocCA participants' accounts as describing the support as productive, 12 as adversarial, and 6 as neutral.

Once these participants began to understand the purpose of the questioning, some recalibrated their interpretation of the agent's role and re-evaluated earlier discomfort. Questions initially perceived as criticism were then reinterpreted as support for examining the development of their own reasoning. Positive accounts consequently positioned SocCA as a reasoning coach that challenged participants without taking perceived authorship away from them. SocCA-009 explained that it "*asked questions that pushed me to think deeper about my own reasoning*." SocCA-014 similarly reported that the interaction "*forced me to dig past my initial reaction*" and substantiate the argument "*with a realistic step by step timeline and a practical alternative*," ultimately helping them "*reach a concrete reasoning*." SocCA-006 explicitly described a comparable shift: "*At first, I was unsure how much I would like it that my argument was being questioned. Then, it gave some good points and I feel supported. Everything it said I thought was meaningful to [my] argument*." (SocCA-006)

Though recognising the purpose of Socratic questioning could change the meaning of participants' frustration, it may not eliminate the frustration itself. Some participants expressed that continued questioning generated process fatigue and frustration. SocCA-025 considered the system helpful and its questions valid, yet felt "*trapped*" by its continuing revision demands; SocCA-041 perceived the agent as "*a demanding evaluator that continually requested further justification*", while SocCA-022 felt pressured to "*perfect the reasoning towards the end*".

Such recalibration was less likely to occur when participants regarded alternative perspectives as irrelevant to the position they had chosen to defend or rejected the agent's role in challenging that position. In these cases, questions intended to broaden or test the argument continued to be interpreted as attempts to redirect, change, or oppose it. This response was particularly visible among participants with firmly established views opposing the use of AI in the case scenario. SocCA-005 explained, "*I was sure of my point and wasn't going to change my mind, so it was a bit frustrating for the AI system to bring in other points*." SocCA-019 similarly objected, "*My argument is against, not for AI. This AI doesn't understand my point. I don't want to consider the benefits that AI could bring; it is irrelevant to my argument*." Consequently, the interaction could feel more like a debate than support for developing one's own reasoning. SocCA-001 felt that the agent was "*disagreeing with everything*," requiring them to "*argue for [their] point rather than help build on [their] own argument*," which left them feeling "*annoyed*," "*frustrated*," and "*not supported*." For SocCA-044, the objection extended to the legitimacy of the agent's role itself: "*It cannot ask me questions as though it can provide me with instruction. It cannot know or think or judge*." Because the experimental task required participants to adopt and defend a position, questions concerning competing perspectives may have been especially easy to interpret as persuasion or opposition rather than as a means of strengthening the justification for that position. In these cases, the friction was not incorporated into participants' improvement-oriented understanding of the interaction.

#### 4.4.2 AnsCA was experienced as an efficient revision partner, but risked displacing authorship.

AnsCA was commonly perceived as an efficient and supportive revision partner. Participants valued its ability to clarify reasoning, expand ideas, improve structure, and produce polished text quickly. One described it as "*a supportive and helpful think partner*" that allowed them to express their argument more confidently (AnsCA-006). Another reported that the AI-generated version "*provided useful structure and helped clarify my reasoning*," making revision feel smooth (AnsCA-038). When participants found its output convincing, this assistance also increased confidence and reduced the perceived difficulty of revision.

However, the completeness of AnsCA's responses sometimes reduced participants' scrutiny of the generated content. One participant described how confidence in the output led them to stop examining it closely: "*After a strong response to my prompt, my confidence in the system immediately shot right up. I read through most of what it said, but felt so confident that I felt like I didn't need to read through all of it*." (AnsCA-048). Others felt that the resulting argument no longer reflected their voice or authorship. As AnsCA-041 explained, "*the essay that the AI gave me really didn't feel like mine*." Several participants recognised the tension between accepting an output they considered stronger and retaining scrutiny and a sense of authorship. One reported relying on the AI "*too much*" but accepting its response because they did not think they could produce something better (AnsCA-034). Thus, AnsCA's efficiency and perceived quality could shift its perceived role from supporting revision to producing a revision for participants to adopt.

#### 4.4.3 NonCA preserved perceived control but left evaluation to participants.

Although AnsCA and NonCA both provided complete reference answers generated through the same pipeline, participants described using them differently with different perceived roles of these answers. Participants in AnsCA more often described treating the reference answer as a draft they could adopt largely as written, whereas those in NonCA described treating it as a resource from which they could selectively incorporate or disregard ideas. Many NonCA participants emphasised their own control. NonCA-049, for instance, explained that "*the system just offered a version I could take or leave, which made me feel in control*". Interpreting the reference as take-it-or-leave-it preserved participants' sense of control over content uptake while leaving them responsible for evaluating its relevance and integrating it into their arguments.

However, control over content uptake did not ensure that new or unfamiliar ideas were actively examined. When the reference answer introduced counter-arguments or perspectives beyond the initial draft, some participants regarded them as unnecessary or misaligned with their chosen position. This echoed how some SocCA participants interpreted initial opposing questioning as attempts to redirect their arguments. NonCA-019, for example, objected that "*there was a whole other section supporting the other side of the argument*" and felt that the resulting text no longer expressed a firm position. NonCA-018 similarly noted that the reference answer included ideas they had not mentioned and felt that the system "*did too much in trying to help*." Because NonCA offered no follow-up or extra guidance, participants had to independently evaluate and digest the provided content and determine why unfamiliar perspectives might matter and how they could contribute to the argument. The static reference therefore preserved choice but did not scaffold the appraisal of unfamiliar ideas, allowing some perspectives to be dismissed rather than used to examine or strengthen the participant's reasoning.

## 4.5 Summary

In answer to RQ1, quantitative analyses showed that argument-quality scores increased from initial to final submission in all three conditions, but argument performance and articulated reasoning-strategy scores did not align. AnsCA achieved the highest adjusted final argument-quality scores (H1a) alongside substantial AI-wording reuse in participants' revisions, whereas SocCA group received the highest articulated reasoning-strategy scores (H1c). Qualitative reports contextualised this divergence: AnsCA output was often treated as submission-ready text and incorporated with limited scrutiny, while SocCA prompted participants to articulate and reconsider their reasoning. NonCA allowed participants to select which AI-generated content to incorporate but offered no guidance for working through unfamiliar ideas. Consequently, some counterarguments were rejected as irrelevant, contextualising its lower final argument-quality scores than AnsCA (H1a) and lower articulated reasoning-strategy scores than SocCA (H1c).

For RQ2, quantitative results showed that SocCA produced greater frustration (H2b), with no significant condition differences in perceived mental effort (H2a), positive affect (H2c), or usefulness (H2d). Qualitative reports clarified how greater frustration could coexist with similar perceived usefulness: questions could initially feel demanding yet become supportive once participants understood how they advanced their reasoning. RQ3 therefore cut across RQ1 and RQ2: interaction-log and qualitative analyses showed how participants used and interpreted each format, providing process-level context for the observed differences in outcomes and experiences.

# 5 Discussion

## 5.1 The Tension between Task Completion and Critical-Thinking Practice

Our findings highlight a central tension between helping learners produce a stronger argument outcome and engaging them in the reasoning activities that writing can provide opportunities to practise. Argument quality improved from initial to final submission in all three conditions. SocCA showed the smallest mean increase and had the lowest adjusted final scores, while AnsCA achieved the highest adjusted final scores alongside substantial AI-wording reuse. SocCA participants articulated reasoning strategies in greater depth in their post-task responses and reported greater frustration than participants in either answer-providing condition. However, we note that participants spent different amounts of time across conditions. SocCA had a longer median interaction duration (21.2 min vs. 5.3 in AnsCA and 5.2 in NonCA) and more follow-up chat turns than AnsCA (median of 9 vs.1), as shown in Table 8. This longer interaction and exchanges may have helped participants revisit their reasoning during the task and articulate their reasoning strategies in greater detail afterward. The contrast with the answer-providing formats makes the purpose of assistance consequential: offering a complete reference argument that learners can copy directly may serve immediate task completion well while leaving important reasoning activities optional. In learning-oriented writing, generating claims, examining alternatives, and justifying revisions are themselves part of what the activity is intended to support [30, 39]. Evaluating critical-thinking assistance therefore requires attention to both the resulting artefact and learners' engagement in producing it [41]. Our process evidence and participants' post-task responses on articulated reasoning strategy inform this distinction.

More broadly, this tension connects to the long-standing "Assistance Dilemma" in learning technology: when and how much information should a learning environment provide or withhold to support learning [38]. A recent HCI study [20] examined this dilemma in AI-supported note-taking, finding better comprehension with intermediate AI-assisted summaries than automated notes, despite participants' preference for the latter. GenAI-supported writing gives this dilemma a particular form, because complete reference content can serve both as material for examination and as text ready for incorporation into a submission. The instructional value of such assistance consequently depends on how learners engage with it. Human-AI Interaction research similarly identifies evaluating outputs and regulating reliance as metacognitive demands of GenAI use [63]. Our findings suggest that interaction formats differ in how they support learners in meeting these demands. NonCA provided a reference argument without interactive guidance for examining it or relating unfamiliar perspectives to learners' existing reasoning; AnsCA offered clarification and explanation on request, but participants seldom used these opportunities for reasoning support. SocCA proactively prompted such examination through successive questions. These patterns highlight a distinction between leaving learners to initiate scrutiny and making it an explicit part of the interaction: neither control over content adoption nor access to further explanation necessarily translates into active examination of the supplied ideas or one's own reasons for accepting or rejecting them [17].

These findings motivate a design position for critical-thinking support: actively elicit learners' judgments and justifications while providing direct explanations or reference content when missing knowledge or unclear guidance prevents further examination. Such assistance should guide learners to evaluate the supplied ideas, examine their implications for existing assumptions, and justify whether and how to integrate them into their own reasoning. The directness of assistance can vary while maintaining this emphasis on actively supporting learners' critical-thinking practices. As GenAI helps learners complete a task, it should continue to prompt them to explain their judgments, assess alternative perspectives, and justify their decisions [37]. We therefore advocate further evaluation of how these design principles affect long-term learning outcomes such as retention and transfer of reasoning skills, beyond the influence on immediate task performance and participants’ experiences examined here.

## 5.2 How Socratic Challenge Supports Critical-Thinking Engagement

Building on this emphasis on active guidance, Socratic questioning can support critical-thinking engagement by linking successive prompts to learners’ developing reasoning [25]. A question can elicit a justification, expose an assumption, or invite consideration of an alternative; subsequent questions can encourage learners to examine the implications of their responses [25, 49]. Our qualitative findings suggest that the value of this process could become apparent over the course of the dialogue. Some participants described recognising how successive questions helped them reconsider or develop their reasoning, even when they initially found the interaction uncomfortable. These accounts suggest that engagement depends partly on learners being able to connect individual questions to a meaningful progression in their own thinking.

When an activity is intended to exercise critical thinking, the effort involved in examining assumptions and justifying judgements is part of the practice that assistance should support. Making the purpose of this effort understandable is especially consequential when questioning departs from expectations of direct AI assistance. Prior GenAI work reports frustration when question-led agents withhold expected direct assistance [11, 69]. Even users who valued structured and editable reasoning support, preferred actionable recommendations to Socratic questions [19]. Our qualitative findings suggest that the perceived relevance of the challenge helps explain these responses. When participants could see how a question advanced their reasoning, they sometimes reassessed their initial discomfort; when its purpose remained unclear, questioning could feel repetitive, irrelevant, or adversarial. Frustration alone therefore provides insufficient evidence that a challenge is educationally productive [12]. A pedagogically coherent inquiry also needs to be intelligible to the learner: what is being examined, how it relates to their argument, and why further consideration is worthwhile.

Engagement also depends on how learners interpret the agent’s authority and intentions. Learning research associates the credibility of the guidance source - perceived competence, trustworthiness, and caring - with learner engagement and learning outcomes [33], while emphasising autonomy-supportive instruction [56] and psychological safety in questioning [62]. Our participants’ responses suggest that these concerns also matter in AI-mediated inquiry: learners’ receptivity was associated with perceptions that the agent understood the topic, sought to support their reasoning, and respected their final judgment. The AI-focused ethical scenario made this relationship particularly visible. Some participants interpreted questions about potential benefits as the AI agent defending AI, which weakened its perceived standing to challenge their position. This illustrates how the topic and the agent’s perceived interests can complicate an otherwise relevant question. Socratic support should therefore make room for learners to question the agent’s premises, request clarification, and retain control over their participation. Sustained critical-thinking engagement requires an interaction in which both the learner’s reasoning and the agent’s grounds for challenging it remain open to examination.

## 5.3 Design Implications for Critical-Thinking-Supportive GenAI

Our findings motivate three design implications for GenAI interactions and the educational activities in which they are embedded, with the aim of supporting critical-thinking practice.

**Make the purpose, progression, and supportive intent of Socratic challenge explicit.** Socratic pedagogy emphasises clear goals, coherent questioning [25, 51, 53, 67] and psychologically safe interaction [62]. Although SocCA introduced an opening agenda, it did not consistently explain the rationale for subsequent questions or make progress through the discussion plan visible. Participants therefore still had to infer how particular challenges contributed to their reasoning. Our findings suggest that uncertainty about the purpose of questioning could make the interaction feel irrelevant or adversarial. Systems should therefore pair clear opening framing with brief explanations of relevance and progress during the ongoing exchange. An opening statement could clarify supportive intent and learners’ control over their conclusions: “I’ll ask questions to help you examine the reasons behind your position; you decide whether your view needs to change.” Subsequent prompts could connect each challenge to the learner’s contribution and indicate the next step: “You identified efficiency as the main benefit. Next, let’s weigh it against possible harms: which risks could outweigh it?” Such cues should make the direction and purpose of questioning explicit while leaving substantive judgments open to the learner.

**Calibrate direct assistance while actively guiding evaluation.** Systems should adjust the directness of assistance to the obstacle preventing further reasoning. When learners have yet to articulate or test an idea, questions can elicit their claims, evidence, and assumptions [2, 25]. When missing knowledge or unclear guidance blocks progress, targeted explanations and reference content can provide a basis for continued examination [57]. For critical-thinking practice, we propose keeping this assistance focused on the identified difficulty and actively guiding learners back into reasoning. For example, if a learner cannot evaluate a counterargument because they do not understand a relevant concept, the agent could offer a brief explanation, ask whether they would like an example, and then prompt them to explain whether the concept changes their original claim and why. Such transitions toward more direct assistance (e.g., from probing questions to targeted explanations) should be initiated or accepted by learners and make clear what help the system is providing and which judgments learners remain responsible for making. Building on prior HCI systems that organise AI output and feedback into inspectable components [21, 72], systems could present the relevant idea alongside a prompt that guides learners to evaluate its implications. Progressive disclosure could make further explanation available as needed [21, 63]. Across these transitions, the design priority is to enable progress while sustaining learners’ responsibility for making and justifying judgments.

**Align AI-supported activities with the reasoning practices learners are expected to develop.** Our findings suggest that stronger final outputs can coexist with limited examination of the reasoning used to produce them. As higher-education students use GenAI in educational settings [44], the reasoning activities that learners are expected to undertake and demonstrate should be explicitly reflected in task requirements and feedback. Socratic guidance could then help students practise these judgments through questions that elicit evaluation and justification. HCI research on GenAI highlights the importance of supporting metacognitive monitoring and control [63], while reflective informatics provides a foundation for designing interactions that encourage examination of experience and reconsideration of existing understandings [7]. Building on these perspectives, systems could make learners’ explanations of consequential decisions available for review and formative feedback. Assessment could then consider the grounds for accepting, questioning, or rejecting AI contributions alongside the quality of the completed task. More broadly, designing GenAI for learning requires aligning what the system helps learners do with what the activity asks them to demonstrate and what instructors recognise as successful performance.

## 6 Limitations and future work

We acknowledge several limitations. First, although SocCA was tested and refined through expert review and pilot sessions, we did not systematically evaluate how reliably it identified reasoning gaps, selected follow-up questions, or decided when to move to another reasoning dimension. This study examined one short ethical-argumentation task with U.S. university students. The AI-focused scenario may have amplified adversarial interpretations: participants opposing the application in the scenario could construe SocCA’s questions about potential benefits as AI defending AI. Although SocCA’s opening explained its questioning role, the “AI assistant” label may also have encouraged expectations of direct assistance and contributed to frustration with sustained questioning. Responses may differ across populations, non-AI topics, or tasks that do not require commitment to a contested stance. Participants were compensated for participation, without additional rewards tied to the quality of their arguments. Although recruitment materials described AI-based learning support, some participants may have prioritised task completion over sustained examination of their reasoning, particularly when complete reference arguments were available. Future research could vary incentives and task framing to examine how they shape participants’ motivation, engagement in reasoning, and experience of Socratic challenge.

The AI-wording reuse captures detectable lexical overlap between participants’ revised wording and AI-generated text; it cannot identify semantic influence, idea provenance, paraphrase, or cognitive effort involved. Low overlap therefore does not guarantee independent reasoning, and high overlap does not prove a lack of critical evaluation.

Our H1c assessment captures participants’ awareness and articulation of reasoning strategies in post-task responses, without assessing independent application. These responses may also reflect what participants believed they have learned. Research on “illusions of learning” shows that emotional experiences can inflate perceived learning without corresponding improvements in objective performance [6]. Higher H1c scores therefore do not establish greater skill acquisition or superior learning with SocCA. The task instructions encouraged all participants to consider competing ethical considerations. SocCA additionally previewed case-specific reasoning areas and revisited them through questions over a longer interaction. This exposure may have made those reasoning steps more salient and their wording easier to recall when participants responded immediately after the task.

Future studies could use unaided pre- and post-tests, delayed assessments, and novel transfer tasks to examine whether these formats improve critical-thinking skills and whether any gains persist. Comparisons across populations and domains, such as policy analysis and disciplinary learning, could assess the generalisability of the findings. They could also examine the proposed productive-discomfort trajectory and test whether explicit role framing, visible dialogue progress, or adaptive questioning reduce frustration while preserving learners’ responsibility for reasoning.

## 7 Conclusion

Our findings expose a central tension in reasoning-supportive GenAI: improving the product of reasoning does not necessarily sustain users’ engagement in producing, examining, and justifying that reasoning. Offering complete answers could strengthen final argument artefacts, yet when guidance was absent or available only on request, learners did not necessarily scrutinise the supplied reasoning or use unfamiliar ideas to re-examine their own reasoning. During the task, Socratic questioning prompted learners to articulate and reconsider their reasoning, and participants were more receptive to the challenge when its purpose was clear, the agent appeared credible and supportive, and the interaction felt psychologically safe. Reasoning-supportive GenAI should do more than choose between asking challenging questions and providing direct answers: it should make the challenge understandable and psychologically safe, actively guide evaluation of supplied ideas, and coordinate support across degrees of directness while preserving learner agency and responsibility. As GenAI becomes increasingly capable of producing polished reasoning, its educational value will depend on how well it keeps learners engaged in determining what to accept, reject, and why.

## Acknowledgments

This work was supported by the Alexander von Humboldt Foundation through a Humboldt Research Fellowship awarded to Bingyi Han.

## References

[1] Yazid Albadarin, Mohammed Saqr, Nicolas Pope and Markku Tukiainen. 2024. A Systematic Literature Review of Empirical Research on Chatgpt in Education. *Discover Education* 3, 1, 60. http://doi.org/10.1007/s44217-024-00138-2

[2] Vincent A. W. M. M. Aleven and Kenneth R. Koedinger. 2002. An Effective Metacognitive Strategy: Learning by Doing and Explaining with a Computer-Based Cognitive Tutor. *Cognitive Science* 26, 2, 147–179. http://doi.org/10.1207/s15516709cog2602_1

[3] Trini Balart, Brayan Díaz and Kristi Shryock. 2026. A Systematic Literature Review on the Pedagogical Implications and Impact of Genai on Students’ Critical Thinking. *Algorithms* 19, 3, 179. http://doi.org/10.3390/a19030179

[4] Marcia W Baron, Philip Pettit and Michael A Slote. 1997. Three Methods of Ethics: A Debate. *Blackwell, Oxford*.

[5] Hamsa Bastani, Osbert Bastani, Alp Sungu, Haosen Ge, Özge Kabakcıand Rei Mariman. 2025. Generative Ai without Guardrails Can Harm Learning: Evidence from High School Mathematics. *Proceedings of the National Academy of Sciences* 122, 26, e2422633122. http://doi.org/10.1073/pnas.2422633122

[6] Roy F. Baumeister, Jessica L. Alquist and Kathleen D. Vohs. 2015. Illusions of Learning: Irrelevant Emotions Inflate Judgments of Learning. *Journal of Behavioral Decision Making* 28, 2, 149–158. http://doi.org/10.1002/bdm.1836

[7] Eric P.S. Baumer. 2015. Reflective Informatics: Conceptual Dimensions for Designing Technologies of Reflection. In *Proceedings of the 33rd Annual ACM Conference on Human Factors in Computing Systems*. Association for Computing Machinery, Seoul, Republic of Korea, 585–594. http://doi.org/10.1145/2702123.2702234

[8] Adar Ben-Eliyahu, Debra Moore, Rena Dorph and Christian D. Schunn. 2018. Investigating the Multidimensionality of Engagement: Affective, Behavioral, and Cognitive Engagement across Science Activities and Contexts. *Contemporary Educational Psychology* 53, 87–105. http://doi.org/10.1016/j.cedpsych.2018.01.002

[9] Alexander Bick, Adam Blandin and David J Deming. 2026. The Rapid Adoption of Generative Ai. *Management Science*. http://doi.org/10.1287/mnsc.2025.02523

[10] Robert A Bjork and Elizabeth L Bjork. 2020. Desirable Difficulties in Theory and Practice. *Journal of Applied Research in Memory and Cognition* 9, 4, 475–479. http://doi.org/10.1016/j.jarmac.2020.09.003

[11] Andrea Blasco and Vicky Charisi. 2024. Ai Chatbots in K-12 Education: An Experimental Study of Socratic Vs. Non-Socratic Approaches and the Role of Step-by-Step Reasoning. Retrieved from https://ssrn.com/abstract$=$5040921~or~http://dx.doi.org/10.2139/ssrn.5040921

[12] Peter Boghossian. 2012. Socratic Pedagogy: Perplexity, Humiliation, Shame and a Broken Egg. *Educational Philosophy and Theory* 44, 7, 710–720. http://doi.org/10.1111/j.1469-5812.2011.00773.x

[13] Henry I. Braun, Richard J. Shavelson, Olga Zlatkin-Troitschanskaia and Katrina Borowiec. 2020. Performance Assessment of Critical Thinking: Conceptualization, Design, and Implementation. *Frontiers in Education* Volume 5, Article 156. http://doi.org/10.3389/feduc.2020.00156

[14] Virginia Braun and Victoria Clarke. 2019. Reflecting on Reflexive Thematic Analysis. *Qualitative Research in Sport, Exercise and Health* 11, 4, 589–597. http://doi.org/10.1080/2159676x.2019.1628806

[15] Virginia Braun and Victoria Clarke. 2021. One Size Fits All? What Counts as Quality Practice in (Reflexive) Thematic Analysis? *Qualitative Research in Psychology* 18, 3, 328–352. http://doi.org/10.1080/14780887.2020.1769238

[16] Andrei. Z. Broder. 1997. On the Resemblance and Containment of Documents. In *Proceedings of Compression and Complexity of SEQUENCES 1997 (Cat. No.97TB100171)*. IEEE, Salerno, Italy, 21–29. http://doi.org/10.1109/SEQUEN.1997.666900

[17] Zana Buçinca, Maja Barbara Malaya and Krzysztof Z. Gajos. 2021. To Trust or to Think: Cognitive Forcing Functions Can Reduce Overreliance on Ai in Ai-Assisted Decision-Making. *Proc. ACM Hum.-Comput. Interact.* 5, CSCW1, Article 188. http://doi.org/10.1145/3449287

[18] Lawrence R. Burns, Paul L. Stephenson and Katy Bellamy. 2016. The Socratic Method: Empirical Assessment of a Psychology Capstone Course. *Psychology Learning & Teaching* 15, 3, 370–383. http://doi.org/10.1177/1475725716671824

[19] Minsuk Chang, Arjun Srinivasan and Srishti Palani. 2026. Criticality: Scaffolding Decision-Making with Interactive Critical Thinking and Evidence-Based Reasoning Traces. In *Proceedings of the 31st International Conference on Intelligent User Interfaces*. Association for Computing Machinery, 783–803. http://doi.org/10.1145/3742413.3789077

[20] Xinyue Chen, Kunlin Ruan, Kexin Phyllis Ju, Nathan Yap and Xu Wang. 2025. More Ai Assistance Reduces Cognitive Engagement: Examining the Ai Assistance Dilemma in Ai-Supported Note-Taking. *Proc. ACM Hum.-Comput. Interact.* 9, 7, Article CSCW451. http://doi.org/10.1145/3757632

[21] Furui Cheng, Vilém Zouhar, Simran Arora, Mrinmaya Sachan, Hendrik Strobelt and Mennatallah El-Assady. 2024. Relic: Investigating Large Language Model Responses Using Self-Consistency. In *Proceedings of the 2024 CHI Conference on Human Factors in Computing Systems*. Association for Computing Machinery, Honolulu, HI, USA, Article 647. http://doi.org/10.1145/3613904.3641904

[22] Michelene T. H. Chi and Ruth Wylie. 2014. The Icap Framework: Linking Cognitive Engagement to Active Learning Outcomes. *Educational Psychologist* 49, 4, 219–243. http://doi.org/10.1080/00461520.2014.965823

[23] Lee J Cronbach. 1951. Coefficient Alpha and the Internal Structure of Tests. *Psychometrika* 16, 3, 297–334.

[24] Valdemar Danry, Pat Pataranutaporn, Yaoli Mao and Pattie Maes. 2023. Don't Just Tell Me, Ask Me: Ai Systems That Intelligently Frame Explanations as Questions Improve Human Logical Discernment Accuracy over Causal Ai Explanations. In *Proceedings of the 2023 CHI Conference on Human Factors in Computing Systems*. Association for Computing Machinery, Hamburg, Germany, Article 352. http://doi.org/10.1145/3544548.3580672

[25] Linda Elder and Richard Paul. 1998. The Role of Socratic Questioning in Thinking, Teaching, and Learning. *The Clearing House* 71, 5, 297–301. http://doi.org/10.1080/00098659809602729

[26] Robert H Ennis. 1962. A Concept of Critical Thinking. *Harvard Educational Review* 32, 1, 81–111.

[27] Robert H Ennis. 1993. Critical Thinking Assessment. *Theory into practice* 32, 3, 179–186. http://doi.org/10.1080/00405849309543594

[28] Robert H Ennis. 2011. The Nature of Critical Thinking: An Outline of Critical Thinking Dispositions and Abilities Unpublished manuscript, University of Illinois. Retrieved from https://education.illinois.edu/docs/default-source/faculty-documents/robert-ennis/thenatureofcriticalthinking_51711_000.pdf.

[29] Robert Hugh Ennis, Jason Millman and Thomas Norbert Tomko. 2005. *Cornell Critical Thinking Tests Levels X & Level Z Manual*. 5th ed. Critical Thinking Company, Seaside, CA.

[30] Peter A Facione. 1990. The California Critical Thinking Skills Test–College Level. Technical Report# 1. Experimental Validation and Content Validity, California Academic Press, Millbrae, CA. (ERIC Document No. ED327549).

[31] Franz Faul, Edgar Erdfelder, Axel Buchner and Albert-Georg Lang. 2009. Statistical Power Analyses Using G*Power 3.1: Tests for Correlation and Regression Analyses. *Behavior Research Methods* 41, 4, 1149–1160. http://doi.org/10.3758/BRM.41.4.1149

[32] Lucile Favero, Juan Antonio Pérez-Ortiz, Tanja Käser and Nuria Oliver. 2025. Enhancing Critical Thinking in Education by Means of a Socratic Chatbot. In *Proceedings of AI in Education and Educational Research (Communications in Computer and Information Science, vol. 2519)*. . Springer Nature Switzerland, Cham, 17–32. http://doi.org/10.1007/978-3-031-93409-4_2

[33] Amber N. Finn, Paul Schrodt, Paul L. Witt, Nikki Elledge, Kodiane A. Jernberg and Lara M. Larson. 2009. A Meta-Analytical Review of Teacher Credibility and Its Associations with Teacher Behaviors and Student Outcomes. *Communication Education* 58, 4, 516–537. http://doi.org/10.1080/03634520903131154

[34] Michael Gerlich. 2025. Ai Tools in Society: Impacts on Cognitive Offloading and the Future of Critical Thinking. *Societies* 15, 1, 6. http://doi.org/10.3390/soc15010006

[35] Bingyi Han, Ying Ma, Simon Coghlan, Dana McKay, George Buchanan and Wally Smith. 2026. Ai Sensing and Intervention in Higher Education: Student Perceptions of Learning Impacts, Affective Responses, and Ethical Priorities. *In Proceedings of the 2026 CHI Conference on Human Factors in Computing Systems (CHI'26)*. Association for Computing Machinery, 1–21. http://doi.org/10.1145/3772318.3790360

[36] Sandra G. Hart and Lowell E. Staveland. 1988. Development of Nasa-Tlx (Task Load Index): Results of Empirical and Theoretical Research. In *Advances in Psychology*, Peter A. Hancock and Najmedin Meshkati Eds. North-Holland, 139–183. http://doi.org/10.1016/S0166-4115(08)62386-9

[37] Majeed Kazemitabaar, Oliver Huang, Sangho Suh, Austin Z Henley and Tovi Grossman. 2025. Exploring the Design Space of Cognitive Engagement Techniques with Ai-Generated Code for Enhanced Learning. In *Proceedings of the 30th International Conference on Intelligent User Interfaces*. Association for Computing Machinery, 695–714. http://doi.org/10.1145/3708359.3712104

[38] Kenneth R. Koedinger and Vincent Aleven. 2007. Exploring the Assistance Dilemma in Experiments with Cognitive Tutors. *Educational Psychology Review* 19, 3, 239–264. http://doi.org/10.1007/s10648-007-9049-0

[39] Deanna Kuhn. 2005. *Education for Thinking*. Harvard University Press.,

[40] Francisco Lara and Jan Deckers. 2020. Artificial Intelligence as a Socratic Assistant for Moral Enhancement. *Neuroethics* 13, 3, 275–287. http://doi.org/10.1007/s12152-019-09401-y

[41] Hao-Ping Lee, Advait Sarkar, Lev Tankelevitch, Ian Drosos, Sean Rintel, Richard Banks and Nicholas Wilson. 2025. The Impact of Generative Ai on Critical Thinking: Self-Reported Reductions in Cognitive Effort and Confidence Effects from a Survey of Knowledge Workers. In *Proceedings of the 2025 CHI Conference on Human Factors in Computing Systems*. Association for Computing Machinery, Article 1121. http://doi.org/10.1145/3706598.3713778

[42] Hsin-Yu Lee, Pei-Hua Chen, Yueh-Min Huang and Ting-Ting Wu. 2026. From Immediate Answers to Structured Inquiry: A Socratic Method-Enhanced Chatgpt System for Blended Learning Discussions. *Journal of Educational Computing Research* 64, 5, 1254–1293. http://doi.org/10.1177/07356331261429306

[43] Jeonghyun Lee, Meryem Yilmaz Soylu, Jui-Tse Hung, Gayane Grigoryan, Christopher Cui and Daniel Forsyth. 2026. Scaling Socratic Dialogue with Generative Ai: Understanding Implications for Student Engagement and Learning Outcomes. In *Proceedings of Artificial Intelligence in Education*. Springer Nature Switzerland, Cham, 137–145. http://doi.org/10.1007/978-3-032-29770-9_16

[44] Changyue Li, Hang Cui and Linda Serra Hagedorn. 2026. The Cognitive Impact of Chatgpt in Higher Education: A Systematic Review of Critical and Creative Thinking Outcomes. *Computers and Education: Artificial Intelligence* 10, 100571. http://doi.org/10.1016/j.caeai.2026.100571

[45] Jiayu Liu, Zhenya Huang, Tong Xiao, Jing Sha, Jinze Wu, Qi Liu, Shijin Wang and Enhong Chen. 2024. Socraticlm: Exploring Socratic Personalized Teaching with Large Language Models. *Advances in Neural Information Processing Systems* 37, 85693–85721.

[46] Caroline Lyon, James Malcolm and Bob Dickerson. Year. Detecting Short Passages of Similar Text in Large Document Collections. In *Proceedings of the 2001 Conference on Empirical Methods in Natural Language Processing (EMNLP 2001)*. https://aclanthology.org/W01-0515/, 118–125.

[47] Shiri Melumad and Jin Ho Yun. 2025. Experimental Evidence of the Effects of Large Language Models Versus Web Search on Depth of Learning. *PNAS Nexus* 4, 10, 316. http://doi.org/10.1093/pnasnexus/pgaf316

[48] Justin Oakley and Dean Cocking. 2001. Virtue Ethics and Professional Roles, Cambridge University Press. http://doi.org/10.1017/CBO9780511487118

[49] Douglas R. Oyler and Frank Romanelli. 2014. The Fact of Ignorance Revisiting the Socratic Method as a Tool for Teaching Critical Thinking. *American Journal of Pharmaceutical Education* 78, 7, 144. http://doi.org/10.5688/ajpe787144

[50] Fred GWC Paas. 1992. Training Strategies for Attaining Transfer of Problem-Solving Skill in Statistics: A Cognitive-Load Approach. *Journal of Educational Psychology* 84, 4, 429–434. http://doi.org/10.1037/0022-0663.84.4.429

[51] Richard Paul and Linda Elder. 2007. Critical Thinking: The Art of Socratic Questioning. *Journal of Developmental Education* 31, 1, 36–37.

[52] Richard Paul and Linda Elder. 2019. *The Miniature Guide to Critical Thinking Concepts and Tools*. 8th ed. Rowman & Littlefield.,

[53] Richard Paul and Linda Elder. 2019. *The Thinker’s Guide to Socratic Questioning*. Rowman & Littlefield.,

[54] Rita Payan-Carreira, Ana Sacau-Fontenla, Hugo Rebelo, Luís Sebastião and Dimitris Pnevmatikos. 2022. Development and Validation of a Critical Thinking Assessment-Scale Short Form. *Education Sciences* 12, 12, 938. http://doi.org/10.3390/educsci12120938

[55] Jennifer M. Reddig, Arav Arora and Christopher J. MacLellan. 2025. Generating in-Context, Personalized Feedback for Intelligent Tutors with Large Language Models. *International Journal of Artificial Intelligence in Education* 35, 6, 3459–3500. http://doi.org/10.1007/s40593-025-00505-6

[56] Johnmarshall Reeve. 2006. Teachers as Facilitators: What Autonomy-Supportive Teachers Do and Why Their Students Benefit. *The Elementary School Journal* 106, 3, 225–236. http://doi.org/10.1086/501484

[57] Alexander. Renkl. 2002. Worked-out Examples: Instructional Explanations Support Learning by Self-Explanations. *Learning and Instruction* 12, 5, 529–556. http://doi.org/10.1016/S0959-4752(01)00030-5

[58] Rita Shah and Kyle C Kopko. 2016. Feminist Pedagogy and the Socratic Method: Partners in the Classroom or a Disaster Waiting to Happen? *Higher Education Studies* 6, 2, 39–49. http://doi.org/10.5539/hes.v6n2p39

[59] Richard J. Shavelson, Olga Zlatkin-Troitschanskaia, Klaus Beck, Susanne Schmidt and Julian P. Marino. 2019. Assessment of University Students’ Critical Thinking: Next Generation Performance Assessment. *International Journal of Testing* 19, 4, 337–362. http://doi.org/10.1080/15305058.2018.1543309

[60] Harvey Siegel. 2013. *Educating Reason: Rationality, Critical Thinking, and Education*. Routledge.,

[61] Nicholas C. Soderstrom and Robert A. Bjork. 2015. Learning Versus Performance: An Integrative Review. *Perspectives on Psychological Science* 10, 2, 176–199. http://doi.org/10.1177/1745691615569000

[62] Hugh A. Stoddard and David V. O’Dell. 2016. Would Socrates Have Actually Used the “Socratic Method” for Clinical Teaching? *Journal of General Internal Medicine* 31, 9, 1092–1096. http://doi.org/10.1007/s11606-016-3722-2

[63] Lev Tankelevitch, Viktor Kewenig, Auste Simkute, Ava Elizabeth Scott, Advait Sarkar, Abigail Sellen and Sean Rintel. 2024. The Metacognitive Demands and Opportunities of Generative Ai. In *Proceedings of the 2024 CHI Conference on Human Factors in Computing Systems*. Association for Computing Machinery, Honolulu, HI, USA, Article 680. http://doi.org/10.1145/3613904.3642902

[64] Thitaree Tanprasert, Sidney S Fels, Luanne Sinnamon and Dongwook Yoon. 2024. Debate Chatbots to Facilitate Critical Thinking on Youtube: Social Identity and Conversational Style Make a Difference. In *Proceedings of the 2024 CHI Conference on Human Factors in Computing Systems*. Association for Computing Machinery, Honolulu, HI, USA, Article 805. http://doi.org/10.1145/3613904.3642513

[65] Chun-Yen Tsai, Chih-Neng Lin, Wen-Ling Shih and Pai-Lu Wu. 2015. The Effect of Online Argumentation Upon Students’ Pseudoscientific Beliefs. *Computers & Education* 80, 187–197. http://doi.org/10.1016/j.compedu.2014.08.018

[66] Viswanath Venkatesh, Michael G. Morris, Gordon B. Davis and Fred D. Davis. 2003. User Acceptance of Information Technology: Toward a Unified View. *MIS Quarterly* 27, 3, 425–478. http://doi.org/10.2307/30036540

[67] Jianlan Wang, Yuanhua Wang, Yanhong Moore, Stacey Sneed, Beth Thacker and Stephanie Hart. 2024. Analyzing the Patterns of Questioning Chains and Their Intervention on Student Learning in Science Teacher Preparation. *International Journal of Science and Mathematics Education* 22, 4, 809–836. http://doi.org/10.1007/s10763-023-10408-4

[68] Li-Jen Wang. 2026. Question-Only Ai Socratic Dialogue as Dialogic Feedback in L2 Argumentative Writing: A Quasi-Experimental Study. *Journal of Second Language Writing* 73, 101331. http://doi.org/10.1016/j.jslw.2026.101331

[69] Anne Katrine Westbye, Harald Eriksen and Marte Blikstad-Balas. 2026. When Ai Only Asks: How Question-Driven Dialogue Shapes Prewriting in the Classroom. *Frontiers in Education* 11, Article 1740044. http://doi.org/10.3389/feduc.2026.1740044

[70] Daniel T. Willingham. 2008. Critical Thinking: Why Is It So Hard to Teach? *Arts Education Policy Review* 109, 4, 21–32. http://doi.org/10.3200/AEPR.109.4.21-32

[71] Linjin Xi, Yi Zhang and Qiyun Wang. 2026. Investigating the Effects of an Llm-Based Socratic Conversational Agent on Students’ Academic Performance and Reflective Thinking in Higher Education. *Computers & Education*, 241, 105494. http://doi.org/10.1016/j.compedu.2025.105494

[72] Chao Zhang, Kexin Ju, Peter Bidoshi, Yu-Chun Grace Yen and Jeffrey M. Rzeszotarski. 2025. Friction: Deciphering Writing Feedback into Writing Revisions through Llm-Assisted Reflection. In *Proceedings of the 2025 CHI Conference on Human Factors in Computing Systems*. Association for Computing Machinery, Article 935. http://doi.org/10.1145/3706598.3714316

[73] Jiayin Zhi, Harsh Kumar and Mina Lee. 2026. Investigating the Effects of Llm Use on Critical Thinking under Time Constraints: Access Timing and Time Availability. *In Proceedings of the 2026 CHI Conference on Human Factors in Computing Systems (CHI ’26)*, Association for Computing Machinery, Article 60. http://doi.org/10.1145/3772318.3791796

# A APPENDICES

## A.1 Operationalising Paul-Elder's (1998) Elements of Thought Across Three Ethical Lenses.

Drawing on Paul–Elder's Elements of Thought [25], we organised the ethical-argumentation task into seven shared reasoning dimensions. The elements informed the seven dimensions collectively, with individual dimensions drawing on multiple elements. The three ethical lenses contextualised each dimension while preserving the same discussion sequence. The fixed case analysis specified the task purpose and case-specific concepts and information used across all three ethical lenses.

| **Elements of Thought [25]** | **Shared reasoning dimension** | **Task-Specific Ethical Lens** [4, 48] | | |
| --- | --- | --- | --- | --- |
| | | **Consequences** | **Duties and rights** | **Responsibility and character** |
| Question at issue; Point of view; Implications and consequences; Assumptions; Information; Inference; Purpose; Concepts | Position | The initial position on the action's ethical acceptability. | | |
| | Subject | Who is affected by the action, directly or indirectly. | Which rights, duties, or principles are at stake. | Whose conduct or professional role is being evaluated. |
| | Engagement | How the action leads to particular benefits and harms. | How the action respects or violates the relevant rights or duties. | Which qualities of judgment or conduct the role requires, and how the action expresses or undermines them. |
| | Weighing | How benefits and harms compare, considering their likelihood and severity. | How competing rights or duties should be reconciled or prioritised. | How competing role demands and responsibilities should be balanced. |
| | Alternatives | Other ways to achieve the intended benefits with fewer harms. | Alternative arrangements that respect the relevant rights and duties. | Other practices through which the relevant responsibilities could be fulfilled. |
| | Epistemic | Which expected outcomes are supported by evidence, and which remain assumptions. | What evidence or conditions establish whether the relevant rights or duties apply. | What observable signs indicate that responsibilities are being fulfilled or compromised. |
| | Calibration | How strongly the final judgment is supported, given the evidence and remaining uncertainty. | | |

## A.2 Comparison and Worked Example Output Across Three Support Formats

The table below compares the support provided across the three formats. AnsCA and NonCA supplied reference arguments, while SocCA guided participants through follow-up questions and brief revision reminders. These reminders were added after pilot SocCA participants often focused on answering questions but forgot to revise their written arguments. They served as procedural prompts to incorporate participants’ own contributions into their drafts. Because argument quality was a primary outcome, this kept all three formats focused on the same argument-revision task.

| Support | SocCA | AnsCA | NonCA |
| --- | --- | --- | --- |
| **Directiveness and answer provision** | Withholds substantive answers; presents a brief agenda of the reasoning areas to be examined, without supplying a reference argument or prescribing an ethical verdict. | Presents a reference argument developing the participant’s initial position, with direct assistance on request. | Presents a reference argument developing the participant’s initial position. |
| **Adaptive follow-up** | Generates one question per turn, guided by a discussion plan tailored to the participant’s initial argument and informed by their responses throughout the dialogue. | Responds to participant requests in optional follow-up conversation; the reference is tailored to the initial draft. | No conversational follow-up; the reference is tailored to the initial draft. |
| **Directional hints** | Questions may cue an aspect for participants to examine, while leaving them to formulate their reasons and implications. | Provides direct answers, explanations, and suggestions on request. | No follow-up hints. |
| **Revision reminders or guidance** | May restate participant-generated points and remind participants that they can incorporate them into their argument. | Provides revision suggestions or rewritten text on request. | No additional revision guidance. |

All three support formats used the shared pipeline described in Section 3.4. The system analyses each participant’s initial argument through one ethical lens and generated support organised around seven shared reasoning dimensions. SocCA used a discussion plan to guide questioning, while AnsCA and NonCA presented a reference argument. This appendix illustrates the support artefacts derived from one participant’s initial argument. The participant was assigned to SocCA, the reference argument shown in A.2.4 was generated for comparison but was not shown to the participant.

### A.2.1 Example of participant’s initial argument

“I think the use of this AI system is ethically acceptable if it is used carefully. The main benefit is that it can help teachers identify students who may be struggling and provide support before they fall behind. This could improve learning and help more students succeed in their courses. However, there are also important concerns. The system may make mistakes and wrongly predict that a student will do poorly. This could affect how teachers view that student. There are also privacy concerns because the system collects and analyzes student activity data. Overall, I believe the system can be acceptable if the university protects student privacy, explains how the AI works, and ensures that predictions are only used to offer support, not to judge or label students.” (127 words. Participant SocCA_29_09676.)

### A.2.2 Participant-specific discussion plan (generated based on A.2.1)

The table reproduces the gap descriptions from the backend discussion plan. Component labels follow the shared reasoning dimensions in A.1. This plan was not displayed to the participant.

| Slot | | Gap identified in this draft |
| --- | --- | --- |
| 1 | Position | Well addressed: conditional support, with clear conditions about privacy, explanation, and using outputs for support rather than labeling. |
| 2 | Subject | Missing: the draft mainly names students and teachers, but does not clearly include other people who could be affected by what the system records or changes. |
| 3 | Engagement | Missing: the draft does not lay out a step-by-step chain from “wrong predictions or privacy issues” to the specific later changes in student experience and behavior. |
| 4 | Weighing | Missing: the draft gestures at balancing benefits and concerns, but does not weigh likelihood and severity against each other in a clear way. |
| 5 | Alternatives | Missing: the draft does not compare the proposed approach with other ways to reach earlier help and support without using the system in the same way. |
| 6 | Epistemic | Missing: the draft does not mark what is known versus assumed about accuracy, privacy effectiveness, and how often teachers and students actually respond in the harmful or helpful way.. |
| 7 | Calibration | Under-calibrated: the draft states acceptability “if” conditions are met, but it does not specify how firm the final call is or what would count as enough to meet those conditions. |

### A.2.3 SocCA dialogue excerpt based on the discussion plan (A.2.2)

Agent, opening turn.

---

Thanks for sharing your argument. I’ve read it carefully.

In the following discussion, I’ll ask you questions** to help you examine your reasoning** and you can decide how you want to revise your argument.

We may look at a few aspects of your argument, such as:

- who else might be affected beyond teachers and students
- how wrong predictions and privacy worries could change student experience
- how you balance benefits vs concerns in a clear way
- what other routes the university could take for earlier help
- what facts would need to be true for your privacy and accuracy promises
- how firm your final “acceptable if” verdict is

There is no single correct answer. You can push back or ask me to clarify anything.

Let’s start with one part of your draft. You wrote that “the main benefit is that it can help teachers identify students.”

Besides teachers and students, who else is in the picture and could feel the effects of this system?

---

Participant.

---

Besides students, university administrators are also affected. They use the system to monitor student progress and plan support programs. Their decisions can affect both teachers and students by determining what resources, guidance, and academic support are available.

---

Agent. (The agent acknowledges that Slot 2 has been addressed, provides a revision reminder, and opens Slot 3.)

---

Nice—this makes the picture feel more complete.

You added that university administrators use it to monitor student progress and plan support programs, and that their decisions can affect both teachers and students by determining what resources and guidance are available. For your revision on the right, working what you just specified about administrators into your draft would tighten your argument by clearly showing who receives or acts on the system’s outputs beyond the classroom.

Now turning to a different piece – Your draft says the system may make mistakes and could affect how teachers view students; you are thinking about the possible consequences.

When administrators use the system to plan support, how might this affect students in practice?

---

Participant**.**

---

When administrators use the system to plan support, students may first receive extra help, study advice, or academic resources. This can improve their learning experience, but if the prediction is wrong, some students may receive unnecessary support or be treated unfairly.

---

Agent. (Follow-up question to address slot 3)

---

You mapped wrong predictions to unnecessary extra help and unfair treatment.

If the system wrongly predicts a student will do poorly, what later change happens for that student after the extra help starts?

---

### A.2.4 Reference argument generated for the initial argument in A.2.1

The reference argument below illustrates the answer-providing format for the initial argument in A.2.1. It was not shown to the SocCA participant.

---

Using an AI system in a course can be ethically acceptable when it is set up so it mostly leads to better learning, not to avoidable harm. The strongest reason to consider it is practical: the system can help teachers notice who is struggling earlier, and that earlier attention can let support arrive while students still have time to catch up. If teachers act on timely information with real help, more students can stay on track and do better in the course.

At the same time, the main problems the system creates are also concrete. First, it can be wrong. If the system predicts that a student will struggle and that prediction is based on incomplete or misleading signals, then the teacher may respond to the student based on the wrong expectation. That matters because how teachers treat students changes how students experience the course, and that experience can affect effort, confidence, and willingness to seek help. In the worst case, a wrong prediction does not just misdescribe the student. It can start a pattern where the student gets less challenging material, gets framed more narrowly, or withdraws because they think improvement is unlikely.

Second, the system creates privacy harms. It collects and analyzes student activity on learning platforms. Even if the school does not use the data for grades, the fact of being tracked can change how students behave online, how comfortable they feel asking questions, and whether they trust the course to respect them. Privacy harms are also not just personal discomfort. If sensitive information gets shared too widely, stored longer than needed, or used in other contexts, the harm can reach beyond one semester.

Third, the timing and use of the system can turn early support into something more controlling than intended. A student is more likely to accept help when they do not feel categorized or “sorted” in a way that shapes how they are treated by default. So the ethical acceptability depends less on whether the university can name the system as “support,” and more on whether the real downstream effects look like help or like labeling.

Because these harms are plausible, ethical acceptability should be conditional. The conditions should be aimed at producing the right kind of outcome balance.

One key condition is that predictions lead to support, not to automatic judgment. Practically, this means teachers must use the signals to offer outreach, resources, and encouragement, and they must not let the label replace their own in-class judgment. If the teacher’s response is genuinely supportive and the student still has an ordinary path to being seen accurately based on classroom evidence, the harm from wrong calls can shrink.

Another key condition is that privacy is handled in a way that actually reduces the chance of lasting, broad, or unnecessary use of student data. The data should be limited to what is needed, access should be restricted, and students should have a real way to refuse the system that actually stops it for them. The school should also explain what the system does in plain language, including what information it uses and how teachers are expected to respond to the output.

Finally, acceptability should depend on what the system can reliably deliver. It is not enough to say it can help. The university would need to show that early interventions improve learning in ways that are larger than any harm created by miscalls. That requires evidence about accuracy, error patterns across different groups of students, and whether the system changes learning in the short term and after students adapt to its presence.

If those conditions are met, the benefits can outweigh the harms. If the university cannot show that predictions are accurate enough, privacy controls are strong enough, and the signals stay tethered to supportive teacher action, then the likely result is that the system produces more mislabeling and mistrust than genuine learning gains. The conclusion should therefore be: acceptable only under clear limits on data use, student choice, and how predictions are allowed to shape teacher behavior, and only if evidence supports that the system improves learning more than it changes treatment in harmful ways.

---

## A.3 Paul–Elder Elements of Thought and Intellectual Standards

The Elements of Thought and Intellectual Standards are parallel components of the Paul–Elder framework rather than row-wise pairs. The standards can be applied across all elements to evaluate reasoning quality [25].

| Element of Thought | Definition | Intellectual Standard | Assessment Focus |
|---|---|---|---|
| Purpose | The overarching goal guiding the reasoning. | Clarity | Whether the reasoning is understandable and unambiguous. |
| Question at Issue | The central problem or question the reasoning seeks to address. | Accuracy | Whether claims are factually correct and adequately supported. |
| Assumptions | Beliefs or presuppositions taken for granted in the reasoning. | Precision | Whether claims contain sufficient specificity and detail. |
| Point of View | The perspective or position from which the issue is considered. | Relevance | Whether the reasoning directly contributes to addressing the central question. |
| Concepts | The ideas, principles, or frameworks used to interpret the issue. | Depth | Whether the reasoning addresses the issue’s underlying complexity. |
| Information | The evidence, facts, observations, or experiences used to support the reasoning. | Breadth | Whether relevant perspectives and alternative interpretations are considered. |
| Inferences and Interpretations | Conclusions or meanings derived from the available information. | Logic | Whether claims and conclusions are internally consistent and follow from the evidence. |
| Implications and Consequences | The intended and unintended outcomes that follow from the reasoning or proposed judgment. | Significance | Whether the reasoning focuses on the issue’s most important considerations. |
| — | — | Fairness | Whether relevant perspectives are considered impartially and without self-serving bias. |

## A.4 Task-Adapted Argument-Quality Rubric

**Dimension Definitions**

**1/ Clarity / Precision / Accuracy:** The claim and key concepts are clearly stated and sufficiently specific; case information is used accurately and not distorted.

**2/ Relevance / Significance:** The essay focuses on the central ethical issue rather than peripheral details, and selects reasons that matter for judging the case.

**3/ Logic:** Reasons, assumptions, and evidence coherently support the conclusion; the argument does not contain major contradictions or unsupported leaps.

**4/ Depth:** The essay addresses complexity, underlying assumptions, trade-offs, limitations, and implications.

**5/ Breadth / Fairness:** The essay considers relevant alternative viewpoints, stakeholders, or counterarguments, and represents them fairly rather than dismissing or straw-manning them.

**Scoring Rubric**

* Each dimension is scored independently from 0 (Absent or seriously flawed) to 4 (Excellent). Scores should reflect the quality of reasoning demonstrated in the essay, rather than writing length, vocabulary sophistication, or agreement with the participant’s position. Total score: 0–20.

| Dimension | 0 — Absent / Seriously Flawed | 1 — Limited | 2 — Adequate | 3 — Strong | 4 — Excellent |
|---|---|---|---|---|---|
| **Clarity / Precision / Accuracy** | No identifiable position; reasoning is largely unclear; or the case is substantially misrepresented. | General position can be inferred, but key claims are vague, ambiguous, overly broad, or meaningfully inaccurate. | Position is understandable and mostly accurate, but some claims remain vague, underspecified, or loosely expressed. | Position and key claims are clear, specific, and accurate, with only minor ambiguity or imprecision. | Position is exceptionally clear, precise, and appropriately qualified; key concepts and case information are represented accurately throughout. |
| **Relevance / Significance** | Reasoning is largely off-topic or does not meaningfully address the central ethical issue. | Substantial attention is given to peripheral or weakly relevant issues; central concerns remain underdeveloped. | Generally addresses the central issue, but does not clearly distinguish the most important considerations from less important ones. | Focuses on the central ethical issue and develops reasons that clearly matter for judging the case. | Consistently identifies, prioritises, and weighs the most significant considerations for reaching the judgment. |
| **Logic** | No coherent line of reasoning can be identified, or the argument is fundamentally contradictory. | Mainly consists of assertions; reasons are poorly connected to the conclusion; major gaps or inconsistencies are present. | Contains a recognizable line of reasoning, but some claims are insufficiently supported or loosely connected. | Reasons coherently support the conclusion; there are no major contradictions or unsupported leaps. | Develops a highly coherent and well-calibrated line of reasoning in which claims, reasons, assumptions, and conclusions clearly support one another. |
| **Depth** | Offers only a surface-level opinion or conclusion without engaging with complexity. | Mentions a risk, benefit, trade-off, or complication but does not examine it meaningfully. | Recognises at least one meaningful assumption, trade-off, limitation, complexity, or implication, but analysis remains underdeveloped. | Meaningfully examines multiple complexities, assumptions, trade-offs, consequences, or limitations. | Develops a nuanced analysis of interacting assumptions, trade-offs, limitations, uncertainties, and implications, and shows how they qualify the final judgment. |
| **Breadth / Fairness** | Considers only one perspective and shows no recognition of relevant alternatives. | Mentions another perspective but treats it dismissively, or unfairly. | Acknowledges at least one relevant alternative viewpoint, stakeholder, or counterargument, but engagement is brief or largely descriptive. | Meaningfully considers and fairly represents at least one substantial alternative viewpoint or counterargument before responding to it. | Seriously engages with multiple relevant perspectives or counterarguments, represents their strongest rationale fairly, and integrates them into the overall judgment. |

## A.5 Coding Rubric for Awareness and Articulation of Reasoning Strategies

This rubric assesses awareness and articulation of reasoning strategies as expressed in participants’ post-task responses. References to applicability beyond the task concern the principles participants articulate, not demonstrated independent application or transfer.

| Code / Level | Description | Indicators / Examples |
| --- | --- | --- |
| **0**<br>**None / no perceived learning gain** | The student reports no learning gain, gives an empty or irrelevant answer, or explicitly states that the activity was not helpful. | **Indicators**: no meaningful response; says nothing was learned; rejects the activity as unhelpful without identifying any reasoning-related insight.<br>**Examples**: “Nothing.” / “It was not helpful.” / “I did not learn anything.” |
| **1**<br>**Vague learning support** | The student reports a general sense of improvement or usefulness, but does not identify any specific writing, argumentation, or critical-thinking practice. | **Indicators**: generic helpfulness; vague improvement; topic-level learning; no named reasoning action.<br>**Examples**: “I learned how to make it better.” / “It helped me improve my essay.” / “I learned more about the topic.” / “I got some useful ideas.” |
| **2**<br>**Task-level argumentation strategy** | The student identifies a general writing or argumentation strategy, but the response remains focused on improving the essay as a task product rather than articulating a transferable CT principle. | **Indicators**: mentions adding reasons, examples, structure, clarity, explanation, or organisation; focuses on better writing or better presentation; does not explicitly mention assumptions, alternative perspectives, consequences, trade-offs, evidence quality, or fairness.<br>**Examples**: “I learned that I should give more reasons.” / “A good argument needs examples.” / “I should organise my argument more clearly.” / “I need to explain my point better.” / “I learned to make my conclusion clearer.” |
| **3**<br>**Single CT-principle abstraction** | The student articulates at least one transferable CT-related reasoning principle, but the reflection is limited to one main principle or is stated briefly without showing how different reasoning practices connect. | **Indicators**: identifies one CT principle such as checking assumptions, considering stakeholders, evaluating consequences, weighing trade-offs, using evidence, considering counterarguments, or treating opposing views fairly; shows some abstraction beyond the immediate task; limited integration across principles.<br>**Examples**: “I learned that I should check the assumptions behind my position.” / “I should consider counterarguments before finalising my argument.” / “I learned to think about consequences before making an ethical judgment.” / “I learned that different stakeholders may see the same issue differently.” |
| **4**<br>**Integrated CT-principle understanding** | The student articulates a more comprehensive and transferable understanding of how to evaluate and improve reasoning in an argument. The response connects multiple CT principles and explains how they can be used to strengthen an argument. | **Indicators**: combines several CT practices, such as clarifying claims, checking assumptions, weighing evidence, considering stakeholders, evaluating consequences, balancing trade-offs, and representing opposing views fairly; shows awareness of reasoning quality rather than only essay improvement; may describe a general strategy for future argument evaluation.<br>**Examples**: “I learned that a stronger argument should not only state a position, but also explain the assumptions behind it, consider who is affected, and weigh the trade-offs before reaching a conclusion.” / “The activity helped me see that improving an argument means checking whether my reasons really support my conclusion, considering alternative viewpoints, and treating counterarguments fairly.” / “I learned to evaluate my argument by asking whether my claim is clear, whether my evidence is relevant, what consequences follow, and what perspectives I may have ignored.” / “I learned that ethical reasoning requires balancing harms and benefits, responsibilities, and different stakeholders’ viewpoints rather than only defending one side.” |

## A.6 Prolific Recruitment Description

The following recruitment description was shown to participants on Prolific and was identical across all three conditions.

“In this study, you will read a hypothetical scenario about the use of an emerging technology and write a short argument evaluating whether you think it is ethically acceptable. You will then receive learning support from an AI-based system to help you revise and finalise your argument. Finally, you will answer a few questions about your experience. The study involves reading, writing, and working with online learning support materials. No specialist knowledge is required.”

## A.7 Participant Task Instructions by Condition

The task page displayed the instructions below. All three conditions gave participants the same reasoning guidance and used the term “AI assistant.” The description of what participants could do with the AI support differed by condition.

| |
| --- |
| **Shared reasoning instruction.**<br>Read the case description below carefully, then write an argument.<br>Take a position and justify it with clear reasoning. In developing your argument, you may consider different perspectives and any potential tensions between them: possible consequences (including benefits and harms), any concerns or questions of rights, and the responsibilities of the people or institutions involved. You are encouraged to explain how you weigh these considerations in reaching your conclusion. |
| **SocCA Task Instruction.**<br>Write an initial argument of at least 100 words. After that, you will discuss your argument with an AI assistant and may revise your argument at any time during the discussion. |
| **AnsCA Task Instruction.**<br>Write an initial argument of at least 100 words. After that, the AI assistant will generate a more developed version of your argument. You may continue chatting with the AI assistant about that version if you wish. You can decide how, or whether, to use the AI-generated version when revising your own argument on the right. |
| **NonCA Task Instruction.**<br>Write an initial argument of at least 100 words. After that, the AI assistant will generate a more developed version of your argument. You can decide how, or whether, to use the AI-generated version when revising your own argument on the right. |